\documentclass[journal]{IEEEtran}

\usepackage{amsmath,amsfonts,amssymb,amsthm}
\usepackage{mathrsfs}
\usepackage{cite}
\usepackage{graphicx}		
\usepackage{booktabs}
\usepackage{etoolbox}

\usepackage{enumitem}
\usepackage{mathtools}
\usepackage{xcolor}
\usepackage{algorithm}
\usepackage{algorithmic}
\usepackage{tikz}
\usetikzlibrary{arrows.meta,positioning,fit,calc,backgrounds}

\newtheorem{theorem}{Theorem}
\newtheorem{lemma}{Lemma}

\newtheorem{proposition}{Proposition}
\theoremstyle{definition}

\allowdisplaybreaks

\begin{document}

\title{Precoded Modulo Sampling}

\author{Guangpu Guo, \IEEEmembership{Graduate Student Member}, \IEEEmembership{IEEE}, and Xiang-Gen Xia, \IEEEmembership{Fellow}, \IEEEmembership{IEEE} 

\thanks{G. Guo and X.-G. Xia are with the Department of Electrical and Computer Engineering, University of Delaware, Newark, DE 19716, USA (e-mails: guangpu@udel.edu and xxia@ee.udel.edu).
This work was supported in part by the National Science Foundation (NSF) under Grant CCF-2246917.
}
}

\maketitle

\begin{abstract}
In this paper, we propose a memoryless precoded modulo sampling framework for vector-valued signals using multiple scalar modulo samplers.
A linear memoryless precoder generates several different linear combinations of the components of each input vector before modulo operations, allowing the vector to be recovered jointly rather than componentwise.
The recovery uses only the modulo measurements taken at the same sampling instant and does not assume any additional signal structure, such as correlations between input vector components.
We investigate how many scalar modulo samplers are needed to recover a signal vector when the recoverable range of each component exceeds the dynamic range of an individual scalar modulo sampler.
To account for quantization errors, we impose a constraint on the precoder that prevents error amplification during reconstruction.
We construct a systematic precoder that achieves the required recoverable region using only $d+1$ scalar modulo samplers with the same dynamic range for a $d$-dimensional input vector, and prove that $d+1$ is the minimum number needed for the recovery.
By comparison, conventional multi-channel modulo sampling for scalar signals, applied separately to each vector component, requires at least $2d$ samplers for the same recoverable region.
We further study robust recovery when the modulo outputs are affected by quantization errors or noise, and show that additional samplers can improve robustness.
Finally, a three-dimensional example with quantization as the only source of error shows that our precoded modulo sampling achieves both the minimum total number of output bits and the minimum number of scalar modulo ADCs using independent uniform scalar quantization.
In contrast, conventional multi-channel modulo sampling applied separately to each input component requires more of both under the same constraint.
\end{abstract}


\section{Introduction}

Acquiring high-dynamic-range (HDR) signals is challenging when their amplitudes exceed the dynamic range of an analog-to-digital converter (ADC).
Conventional ADCs may clip such signals at their saturation limits, losing information about amplitudes beyond these limits.
Modulo sampling instead maps large-amplitude inputs into a bounded interval through periodic folding \cite{OrdentlichEtAl2018,BhandariKrahmerRaskar2021}.
However, different input values can produce the same modulo output, so recovering signals over a range larger than the dynamic range of an individual modulo sampler requires resolving this ambiguity.
Many existing modulo sampling methods resolve this ambiguity by exploiting structure in the underlying signal.
For bandlimited signals, relationships (or correlations) among samples taken at different times (with higher than Nyquist sampling rates) or spatial locations can be used to recover the original amplitudes \cite{BhandariKrahmerRaskar2021,BhandariKrahmerPoskitt2022,YanLiGanLiuLi2026,FlorescuBhandari2025}.
Other approaches exploit signal sparsity or spectral structure \cite{GuoBhandari2023FRI,GuoZhuBhandari2024,GuoBhandari2025OffGrid}.

Another approach is multi-channel modulo sampling, which uses multiple modulo samplers with different dynamic ranges to sample the same signal at a single sampling instant \cite{GanLiu2020,GongGanLiu2021}.
By combining their outputs using the Chinese remainder theorem (CRT) and its robust variants \cite{WangXia2010,XiaoXiaWang2014,GuoXia2026Tradeoff}, the signal can be recovered over a range larger than the dynamic range of any individual sampler, without relying on additional signal structure, for example, correlation.
Further studies have investigated the selection of sampler dynamic ranges, sensitivity to threshold variations in modulo ADCs, quantization bit depth, noise robustness, asynchronous acquisition, and applications such as compressive power-spectrum sensing \cite{YanGanHuLiu2024,YanGanLiuHu2026,YanGanZhang2025,YanLiGanLiuLi2026Bits,Florescu2025Multichannel,GuoBhandari2026Async,CaoYangMaNandi2026}.

Modulo sampling has also been studied for vector-valued signals.
Gaussian-integer-based multi-channel modulo sampling combines the real and imaginary components of complex-valued signals before scalar modulo sampling \cite{GongGanLiu2021}.
Some methods use scalar modulo samplers to sample individual components of correlated vector processes or linear combinations of sparse vectors \cite{WeissEtAl2022Vector,ShahHegde2021,PrasannaSriramMurthy2021}.
In contrast, lattice modulo sampling folds the entire input vector into the Voronoi cell of a lattice rather than using scalar modulo samplers, and exploits bandlimited signal structure for reconstruction \cite{KvichEldar2026}.

In this paper, we consider multi-channel modulo sampling for vector-valued signals, where no correlation or structure across the components of a vector is assumed.
For a vector-valued signal, a natural approach is to apply conventional multi-channel modulo sampling for scalar signals separately to each vector component.
However, this requires additional modulo samplers for every component, increasing the hardware cost as the vector dimension grows.
The Gaussian-integer-based method in \cite{GongGanLiu2021} also uses four scalar modulo samplers for a complex-valued signal with two real components, equivalent to two samplers per component in terms of channel count, although it combines the two components before sampling.
This raises a natural question: can we reduce the number of scalar modulo samplers needed to extend the recoverable range of each vector component beyond the dynamic range of an individual modulo sampler?

To answer this question, we introduce memoryless precoded modulo sampling, a general framework in which a linear memoryless precoder forms several scalar linear combinations of the components of an input vector.
Each linear combination is sampled by one scalar modulo sampler, with each sampler corresponding to one modulo sampling channel and potentially having a different dynamic range.
This allows the components of an input vector to share sampling channels for recovery, rather than requiring separate additional channels for each component.
Each nonzero weight of the precoder corresponds to a weighted connection from a component of an input vector to a sampling channel in the implementation.
The resulting modulo outputs, all acquired at the same sampling instant, may be quantized independently or jointly and are then processed together for reconstruction.
With suitable choices of the precoder and the dynamic ranges of the samplers, the framework includes scalar multi-channel modulo sampling and Gaussian-integer-based sampling as special cases \cite{GanLiu2020,GongGanLiu2021}.
Without quantization, it can also obtain lattice modulo samples \cite{KvichEldar2026} for any full-rank lattice using only scalar modulo samplers and digital processing.

In practice, the dynamic range of each scalar modulo sampler is limited by its hardware \cite{LiYanGanLiLiu2026}.
We therefore ask how many scalar modulo samplers and weighted connections in the precoder are needed to extend the recoverable range of each component of a $d$-dimensional signal vector to any integer multiple of the maximum allowed dynamic range of samplers.
Simply attenuating the input through the precoder, for example by dividing it by a large constant, could enlarge the recoverable range without increasing the number of samplers.
However, recovering the original input would also amplify errors in the modulo outputs, including quantization errors.
Preserving reconstruction accuracy is an important motivation for modulo sampling \cite{BernardoShahEldar2025}.
We therefore impose a constraint on the precoder to prevent such error amplification.
To better examine the role of precoding alone in extending the recoverable region, we first consider modulo outputs before quantization.

Under the above conditions, we construct a systematic precoder that uniquely recovers a preset recoverable region using only $d+1$ scalar modulo samplers and $2d$ weighted connections, with the same dynamic range for all samplers.
We prove that both numbers $d+1$ and $2d$ are the minimum possible and provide an exact reconstruction algorithm requiring only $O(d)$ arithmetic operations.
By comparison, conventional multi-channel modulo sampling for scalar signals, when applied separately to each vector component, requires at least $2d$ samplers for the same recoverable region.

The proposed systematic precoder uses $d$ systematic channels, each directly sampling one component of an input vector, and only one additional mixing channel that combines all the components of the input vector for joint recovery.
Although each component of an input vector has its own unknown folding integer, a single mixing channel is sufficient to determine all of the unknown folding integers jointly, rather than requiring an additional channel for each component.
We explain why this is possible from the perspective of vector remainders, which also provides insights into how other systematic precoders can be designed.
This interpretation further reveals a connection to the MD-CRT \cite{MD1,MD2,gMDCRT,GuoXia2026,LiSunLiaoXia2026MD,LiSunLiaoXia2026} and allows the construction to be extended to multiple mixing channels.

We further study the robustness of systematic precoded modulo sampling under bounded errors in the modulo outputs, which may include the effects of signal noise and quantization errors before and after modulo operations.
Using three systematic precoders with one, $d$, and $d+1$ mixing channels as analytical case studies, we show how additional mixing channels can improve error tolerance while maintaining the same recoverable region and reconstruction accuracy.
For the precoder with $d+1$ mixing channels, we also develop a robust reconstruction algorithm requiring only $O(d)$ arithmetic operations.
Finally, a three-dimensional example with quantization as the only source of error compares the proposed precoded modulo sampling with conventional multi-channel modulo sampling applied separately to each input component.
For the same recoverable region, reconstruction accuracy, and limit on the output bits of each scalar modulo ADC, the proposed precoder achieves both the minimum total number of output bits and the minimum number of scalar modulo ADCs using independent uniform scalar quantization, whereas the conventional method requires more of both.

The remainder of this paper is organized as follows.
Section~\ref{s2} introduces the memoryless precoded modulo sampling framework.
Section~\ref{s3} establishes the fundamental limits on the numbers of scalar modulo samplers and weighted connections, and Section~\ref{s4} presents a systematic precoder and its connection to MD-CRT.
Section~\ref{s5} investigates robust recovery.
Section~\ref{s6} presents numerical simulations, and Section~\ref{s7} concludes the paper.

\noindent\textit{Notation:}
The sets of real numbers and integers are denoted by $\mathbb R$ and $\mathbb Z$, respectively.
Bold lowercase and uppercase symbols denote vectors and matrices, respectively.
The superscript $(\cdot)^\top$ denotes transpose, and $\mathbf I_d$ denotes the $d\times d$ identity matrix.
For $z\in\mathbb R$, $\lfloor z\rfloor$ and $\lceil z\rceil$ denote the floor and ceiling operations, respectively, which are applied componentwise to vectors.
For a vector $\boldsymbol v$ and a matrix $\mathbf A$, $\|\boldsymbol v\|_p$ denotes the $\ell_p$ norm, and $\|\mathbf A\|_2$ denotes the spectral norm.
For a matrix $\mathbf M$ and a set $\mathcal S$ of vectors with compatible dimensions, we write $\mathbf M\mathcal S=\{\mathbf M\boldsymbol v:\boldsymbol v\in\mathcal S\}$.

\section{Memoryless Precoded Modulo Sampling Framework}\label{s2}

In this section, we introduce the general memoryless precoded modulo sampling framework and discuss its connections to existing modulo sampling methods.

\subsection{Precoded Modulo Sampling Model}\label{s2_1}

Let
\[
\boldsymbol{x} = (x_1,\ldots,x_d)^\top \in\mathbb R^d
\]
be a vector of $d$ simultaneous real-valued input samples at one sampling instant and no correlations or structures between the components $x_i$ is assumed.
Before modulo sampling, the input vector $\boldsymbol x$ is linearly precoded with a memoryless precoder as follows.
Let
\begin{equation}\label{eq:s2_precoding_matrix}
\mathbf H =
\begin{pmatrix}
\boldsymbol h_1^\top\\
\vdots\\
\boldsymbol h_m^\top
\end{pmatrix}
\in\mathbb R^{m\times d}
\end{equation}
be the \emph{precoding matrix}, where $m$ denotes the number of modulo sampling channels, each equipped with one scalar modulo sampler.
Thus, the number of scalar modulo samplers is also $m$.
In the implementation of the precoder, each nonzero entry $h_{ji}$ of $\mathbf H$ represents a \textit{weighted connection} from the input component $x_i$ to the $j$-th modulo sampling channel.
We denote the total number of such weighted connections by $\operatorname{nnz}(\mathbf H)$, which is the number of nonzero entries in the precoding matrix $\mathbf H$.

For each $j=1,\ldots,m$, the $j$-th modulo sampling channel first forms the scalar linear combination $\boldsymbol h_j^\top\boldsymbol x$ and then feeds it into a scalar modulo sampler with dynamic range $\delta_j>0$.
The modulo outputs of these scalar modulo samplers are
\begin{equation}\label{eq:s2_general_measurement}
y_j = \mathcal M_{\delta_j}\left(\boldsymbol h_j^\top\boldsymbol x\right),
\qquad j=1,\ldots,m,
\end{equation}
where $\mathcal M_{\delta_j}(z)=z-\delta_j\left\lfloor z/\delta_j+1/2\right\rfloor\in[-\delta_j/2,\delta_j/2)$ denotes the centered scalar modulo operation with dynamic range $\delta_j$ for $z\in\mathbb R$.
This is the same modulo operation used in self-reset ADCs (SR-ADCs) for modulo sampling \cite{BhandariKrahmerRaskar2021,GanLiu2020}.

\begin{figure}[htbp]
    \centering
    \includegraphics[width=\columnwidth]{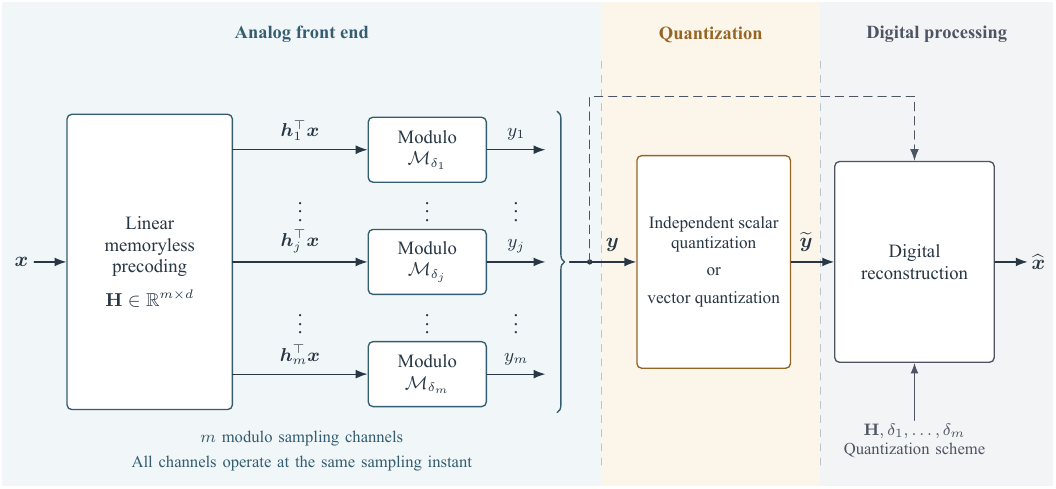}
    \caption{General memoryless precoded modulo sampling framework.}
    \label{fig:adc_framework}
\end{figure}

Let
\[
\boldsymbol y = (y_1,\ldots,y_m)^\top \in \mathbb R^m
\]
denote the modulo output vector.
These $m$ outputs may then be quantized independently using scalar quantization or jointly using vector quantization.
In either case, let $\widetilde{\boldsymbol y}$ denote the resulting quantized vector for either storage or transmission.
Our goal is to recover $\boldsymbol x$ from $\boldsymbol y$, or estimate $\boldsymbol x$ from $\widetilde{\boldsymbol y}$ when quantization is applied, using the known precoding matrix $\mathbf H$, the dynamic ranges $\delta_1,\ldots,\delta_m$ of the scalar modulo samplers, and the quantization scheme when applicable.

We first characterize the regions over which the modulo output vector $\boldsymbol y$ uniquely determines the input vector $\boldsymbol x$.
We call $\mathcal X\subseteq\mathbb R^d$ a \emph{recoverable region}, or say that $\mathcal X$ is \emph{uniquely recoverable}, if, for any two input vectors $\boldsymbol x,\boldsymbol x'\in\mathcal X$, their corresponding modulo output vectors $\boldsymbol y$ and $\boldsymbol y'$ satisfy $\boldsymbol y=\boldsymbol y'$ only if $\boldsymbol x=\boldsymbol x'$.
For scalar inputs, i.e., $d=1$, we refer to a recoverable interval as a \emph{recoverable range}.
The following theorem gives a necessary and sufficient condition for $\mathcal X$ to be uniquely recoverable.

\begin{theorem}\label{thm:s2_unique_recoverability}
$\mathcal X\subseteq\mathbb R^d$ is a recoverable region if and only if there is no nonzero vector $\boldsymbol v\in\mathcal X-\mathcal X$ such that
\begin{equation}\label{eq:s2_unique_recoverability}
\boldsymbol h_j^\top\boldsymbol v \in \delta_j\mathbb Z,
\quad \text{for all } j=1,\ldots,m,
\end{equation}
where $\mathcal X-\mathcal X = \left\{ \boldsymbol x-\boldsymbol x': \boldsymbol x,\boldsymbol x'\in\mathcal X \right\}$.
\end{theorem}

\begin{proof}
Consider any two input vectors $\boldsymbol x,\boldsymbol x'\in\mathcal X$, and let $\boldsymbol y,\boldsymbol y'$ be their corresponding modulo output vectors.
For each $j=1,\ldots,m$, the definition in \eqref{eq:s2_general_measurement} gives $y_j=y_j'$ if and only if $\boldsymbol h_j^\top(\boldsymbol x-\boldsymbol x')\in\delta_j\mathbb Z$.
Thus, $\boldsymbol y=\boldsymbol y'$ if and only if $\boldsymbol v=\boldsymbol x-\boldsymbol x'$ satisfies \eqref{eq:s2_unique_recoverability}.
Since $\boldsymbol v\in\mathcal X-\mathcal X$ and $\boldsymbol x\ne\boldsymbol x'$ is equivalent to $\boldsymbol v\ne\boldsymbol 0$, the region $\mathcal X$ is uniquely recoverable if and only if no nonzero vector $\boldsymbol v\in\mathcal X-\mathcal X$ satisfies \eqref{eq:s2_unique_recoverability}.
\end{proof}

The proposed model also includes several existing sampling architectures.
When $d=1$ and $\mathbf H=\boldsymbol 1_m$, i.e., the $m$-dimensional all-one vector, the model reduces to scalar multi-channel modulo sampling, where the same input is sampled by multiple scalar modulo samplers with different dynamic ranges \cite{GanLiu2020}.
For $d>1$, conventional multi-channel modulo sampling for scalar signals can be applied separately to each input component.
This corresponds to a special case of our framework in which each row of $\mathbf H$ contains exactly one nonzero entry, so each modulo sampling channel samples only one input component.
Gaussian-integer-based multi-channel modulo sampling in \cite{GongGanLiu2021} is also a special case of our framework with $d=2$, where the real and imaginary parts of a complex-valued input are treated as the two components of a real input vector.
Other existing methods sample vector inputs using multiple scalar modulo measurements, with or without linear combinations of the input components, but exploit additional signal information, such as sparsity or spatial and temporal correlations, during reconstruction
\cite{WeissEtAl2022Vector,ShahHegde2021,PrasannaSriramMurthy2021}.
Such additional signal structural assumptions are not required in our proposed recovery setting in this paper.

\subsection{Lattice Modulo Sampling and Vector Remainders}\label{s2_2}

For a scalar input, modulo sampling folds the input into an interval.
For a vector input, applying scalar modulo operations independently to its components folds the vector into a hyperrectangle.
Lattice modulo sampling instead folds the vector into the Voronoi cell of a full-rank lattice \cite{KvichEldar2026}.
Let $\mathbf B\in\mathbb R^{d\times d}$ be any nonsingular matrix, and let $\Lambda\triangleq\mathbf B\mathbb Z^d$ be the lattice it generates, with $\mathcal V_\Lambda$ denoting its Voronoi cell centered at the origin.
The lattice modulo sample of $\boldsymbol x$ is defined as
\begin{equation}\label{eq:s2_lattice_modulo}
\mathcal M_\Lambda(\boldsymbol x) =\boldsymbol x-\mathcal Q_\Lambda(\boldsymbol x),
\end{equation}
where $\mathcal Q_\Lambda(\boldsymbol x)=\arg\min_{\boldsymbol\lambda\in\Lambda} \|\boldsymbol x-\boldsymbol\lambda\|_2$ denotes a nearest lattice point to $\boldsymbol x$, with ties resolved by a fixed translation-consistent rule.
Thus, $\mathcal M_\Lambda(\boldsymbol x)\in\mathcal V_\Lambda$.
The work \cite{KvichEldar2026} also proposes a theoretical analog implementation based on detecting Voronoi-cell boundary crossings, rather than using scalar modulo samplers.
We next show that our proposed precoded framework can obtain the same lattice modulo samples using multiple scalar modulo samplers and digital processing.

For the nonsingular matrix $\mathbf B$, its \textit{centered fundamental parallelepiped (FPD)} is defined as $\mathcal P(\mathbf B)=\mathbf B[-1/2,1/2)^d$.
For any $\boldsymbol x\in\mathbb R^d$, there exists a unique integer vector $\boldsymbol k\in\mathbb Z^d$ such that $\boldsymbol r=\boldsymbol x-\mathbf B\boldsymbol k \in\mathcal P(\mathbf B)$.
We call $\boldsymbol r$ the \emph{vector remainder} of $\boldsymbol x$ modulo $\mathbf B$ in the centered FPD.
This $\boldsymbol{r}$ generally differs from the lattice modulo sample \cite{KvichEldar2026} in \eqref{eq:s2_lattice_modulo} that lies in the Voronoi cell $\mathcal V_\Lambda$.
This vector remainder can, on the other hand, be obtained within our framework.

\begin{theorem}\label{thm:s2_matrix_remainder}
For any nonsingular matrix $\mathbf B\in\mathbb R^{d\times d}$, consider $d$ scalar modulo samplers with a common dynamic range $\Delta$ and the precoding matrix $\mathbf H=\Delta\mathbf B^{-1}$.
Let $\boldsymbol y=\mathcal M_\Delta(\Delta\mathbf B^{-1}\boldsymbol x)$ denote the modulo output vector from the precoded modulo sampling, where $\mathcal M_\Delta(\cdot)$ is applied componentwise.
Then the vector remainder of $\boldsymbol x$ modulo $\mathbf B$ in $\mathcal P(\mathbf B)$ is given by
\begin{equation}\label{eq:s2_matrix_remainder}
\boldsymbol r=\frac{1}{\Delta}\mathbf B\boldsymbol y.
\end{equation}
\end{theorem}

\begin{proof}
By the definition of the centered scalar modulo operation, there exists $\boldsymbol k\in\mathbb Z^d$ such that
$\frac{\boldsymbol y}{\Delta} =\mathbf B^{-1}\boldsymbol x-\boldsymbol k \in[-1/2,1/2)^d$.
Therefore, $\frac{1}{\Delta}\mathbf B\boldsymbol y =\boldsymbol x-\mathbf B\boldsymbol k \in\mathcal P(\mathbf B)$,
which is exactly the vector remainder of $\boldsymbol x$ modulo $\mathbf B$.
\end{proof}

Since $\boldsymbol x-\boldsymbol r=\mathbf B\boldsymbol k \in\Lambda$ for some $\boldsymbol k\in\mathbb Z^d$, the nearest lattice points satisfy $\mathcal Q_\Lambda(\boldsymbol x)=\mathcal Q_\Lambda(\boldsymbol r)+\mathbf B\boldsymbol k$.
Therefore,
\begin{equation}\label{eq:s2_lattice_conversion}
\mathcal M_\Lambda(\boldsymbol x) =\boldsymbol x-\mathcal Q_\Lambda(\boldsymbol x) =\boldsymbol r-\mathcal Q_\Lambda(\boldsymbol r).
\end{equation}
Thus, the lattice modulo sample $\mathcal M_\Lambda(\boldsymbol x)$ can be obtained from the modulo output vector $\boldsymbol y$ in our proposed framework through digital processing.
Conversely, since $\boldsymbol x-\mathcal M_\Lambda(\boldsymbol x)\in\Lambda$, we have
\[
\boldsymbol y
=\mathcal M_\Delta\left(
\Delta\mathbf B^{-1}\mathcal M_\Lambda(\boldsymbol x)
\right).
\]
Thus, before quantization, the lattice modulo sample obtained by the method in \cite{KvichEldar2026} can also be converted into the vector remainder $\boldsymbol r$ through digital processing.

For a general nonsingular matrix $\mathbf B$, the conversion in \eqref{eq:s2_lattice_conversion} requires a nearest-lattice-point computation, whose complexity depends on the lattice structure.
If the columns of $\mathbf B$ are orthogonal, the centered FPD $\mathcal P(\mathbf B)$ coincides with the Voronoi cell $\mathcal V_\Lambda$, up to the boundary convention \cite{Wuebben2011}, and no additional conversion is needed.

In lattice modulo sampling \cite{KvichEldar2026}, signal reconstruction exploits its bandlimited structure across sampling instants.
Here, we consider recovering a vector input using only measurements taken at the same sampling instant, without relying on additional signal structure or correlation.
In this setting, the multi-channel modulo sampling principle for scalar signals \cite{GanLiu2020,YanGanHuLiu2024} can be extended to vector-valued signals by acquiring multiple vector remainders of the same input vector.
The Gaussian-integer-based method in \cite{GongGanLiu2021} can be viewed as a two-dimensional example of this approach, where each complex modulus corresponds to a rotated square lattice.
More generally, by Theorem~\ref{thm:s2_matrix_remainder}, each group of $d$ modulo sampling channels in our proposed framework can obtain one vector remainder of the input vector $\boldsymbol x$ modulo a prescribed nonsingular matrix $\mathbf B$, called matrix modulus.
Using different matrix moduli, our framework can therefore obtain multiple vector remainders of the same input vector.
The same set of vector remainders can also be obtained using multiple lattice modulo samplers based on \cite{KvichEldar2026}, through the digital conversion described above.
For suitable matrix moduli and recoverable regions, these vector remainders can be jointly processed using MD-CRT or robust MD-CRT for recovery \cite{MD1,MD2,gMDCRT,GuoXia2026,LiSunLiaoXia2026MD,LiSunLiaoXia2026}.
With quantization, however, the two approaches involve different sampling front ends and quantization processes.
Comparing their reconstruction performance in the presence of quantization is not the focus of this paper and is left for future work.

\section{Fundamental Limits of Precoded Modulo Sampling}\label{s3}

In practice, each scalar modulo sampler has a limited dynamic range.
In this section, we establish fundamental lower bounds on the numbers of scalar modulo samplers and weighted connections in the precoder required to achieve a recoverable region in which each component spans a range larger than the maximum allowed dynamic range of a scalar modulo sampler, independently of the reconstruction algorithm.

Let $\Delta>0$ denote the largest dynamic range allowed for each scalar modulo sampler, i.e.,
\begin{equation}\label{eq:s3_period_constraint}
0<\delta_j\le\Delta,\qquad j=1,\ldots,m.
\end{equation}
For an integer $q\ge2$, we consider the recoverable region
\begin{equation}\label{eq:s3_target_region}
\mathcal X_q=
\left[-\frac{q\Delta}{2},\frac{q\Delta}{2}\right)^d.
\end{equation}
Here we use $\mathcal X_q$ for a general dimension $d$ and indicate a specific dimension by a superscript, such as $\mathcal X_q^{(3)}$ for $d=3$.
For $\mathcal X_q$, the recoverable range of each input component has width $q\Delta$, which is $q$ times the maximum allowed dynamic range $\Delta$.
However, extending the recoverable region should not compromise reconstruction accuracy after quantization, which is an important consideration in modulo sampling \cite{BernardoShahEldar2025}.
Simply attenuating an input before sampling, for example by dividing an input by a large constant as part of the precoding, can enlarge the recoverable region, but it also amplifies errors in the modulo outputs, including quantization errors, when reconstructing the original input.
For example, choosing $\mathbf H=\mathbf I_d/q$ and $\delta_j=\Delta$ allows unique recovery over $\mathcal X_q$ using only $d$ scalar modulo samplers, but errors in the modulo outputs are amplified by a factor of $q$ when reconstructing the original input vector.
We therefore impose an additional condition on the precoder to prevent such error amplification to have a fair treatment compared to the conventional modulo sampling \cite{OrdentlichEtAl2018,BhandariKrahmerRaskar2021,BhandariKrahmerPoskitt2022,YanLiGanLiuLi2026,FlorescuBhandari2025,GuoBhandari2023FRI,GuoZhuBhandari2024,GuoBhandari2025OffGrid,GanLiu2020}, such that it will not cause the noise enhanced at the receiver side.

To make this requirement precise, consider recovering the input vector $\boldsymbol x$ from quantized modulo outputs.
For each $j=1,\ldots,m$, the scalar modulo sampler in the $j$-th modulo sampling channel folds $\boldsymbol h_j^\top\boldsymbol x$ to $y_j=\boldsymbol h_j^\top\boldsymbol x-\delta_j k_j$, where $k_j\in\mathbb Z$ is the corresponding folding integer.
Let $\widetilde{\boldsymbol y}=\boldsymbol y+\boldsymbol e$ denote the quantized output vector, where $\boldsymbol e=(e_1,\ldots,e_m)^\top\in\mathbb R^m$ is the quantization error vector.
Suppose that the digital processor correctly determines the folding integers $k_1,\ldots,k_m$.
By adding back $\delta_j k_j$, it obtains $\widetilde z_j=\widetilde y_j+\delta_j k_j=\boldsymbol h_j^\top\boldsymbol x+e_j$ for each channel.
Collecting these values gives $\widetilde{\boldsymbol z}=\mathbf H\boldsymbol x+\boldsymbol e$.

We now consider estimating the input vector $\boldsymbol x$ from $\widetilde{\boldsymbol z}$.
If $\mathbf H$ has full column rank, the least-squares estimate is $\widehat{\boldsymbol x}=\mathbf H^\dagger\widetilde{\boldsymbol z}$, where $\mathbf H^\dagger$ denotes the Moore--Penrose pseudoinverse.
Then, the estimation error satisfies
\[
\|\widehat{\boldsymbol x}-\boldsymbol x\|_2 =\|\mathbf H^\dagger\boldsymbol e\|_2 \le\|\mathbf H^\dagger\|_2\|\boldsymbol e\|_2 =\frac{1}{\sigma_{\min}(\mathbf H)}\|\boldsymbol e\|_2,
\]
where $\sigma_{\min}(\mathbf H)$ denotes the smallest singular value of the precoding matrix $\mathbf H$.
Thus, if $\sigma_{\min}(\mathbf H)<1$, errors in the modulo outputs can be amplified when referred back to the input, even when the folding integers $k_1,\ldots,k_m$ are correctly recovered.
To prevent such amplification, we impose the following condition on the precoder:
\begin{equation}\label{eq:s3_gain_condition}
\|\mathbf H\boldsymbol v\|_2 \ge\|\boldsymbol v\|_2,
\qquad
\text{for every }\boldsymbol v\in\mathbb R^d.
\end{equation}
This condition requires $\sigma_{\min}(\mathbf H)\ge1$.
Importantly, this condition applies to the precoder as a whole rather than to each individual channel.
Individual channels may attenuate, amplify, or mix input components, as long as the overall precoder satisfies this condition.

Under \eqref{eq:s3_period_constraint} and \eqref{eq:s3_gain_condition}, we establish lower bounds on the numbers of scalar modulo samplers and weighted connections in the precoder $\mathbf H$ required for unique recovery over $\mathcal X_q$.
To better examine the role of precoding alone in extending the recoverable region, we consider the modulo outputs in \eqref{eq:s2_general_measurement} before quantization.
Robust recovery in the presence of quantization errors or noise is studied in Section~\ref{s5}.

\subsection{Minimum Number of Scalar Modulo Samplers}\label{s3_1}

We first ask how many scalar modulo samplers are necessary for unique recovery over $\mathcal X_q$, i.e., the minimum value of $m$ in \eqref{eq:s2_precoding_matrix} for a given input dimension $d$.

\begin{lemma}\label{lm:s3_channel_lower_bound}
Under \eqref{eq:s3_period_constraint} and \eqref{eq:s3_gain_condition}, if $\mathcal X_q$ in \eqref{eq:s3_target_region} is uniquely recoverable, then the number $m$ of scalar modulo samplers must satisfy
\begin{equation}\label{eq:s3_channel_lower_bound}
m\ge d+1.
\end{equation}
\end{lemma}

\begin{proof}
From \eqref{eq:s3_gain_condition}, there cannot exist a nonzero vector $\boldsymbol v\in\mathbb R^d$ such that $\mathbf H\boldsymbol v=\boldsymbol 0$.
Hence, $\mathbf H$ has rank $d$.
Since $\mathbf H\in\mathbb R^{m\times d}$, its rank cannot exceed $m$, and we must have $m\ge d$.

It remains to show that $m=d$ is also insufficient.
Suppose $m=d$.
Then $\mathbf H$ is square and nonsingular.
Let $\mathbf P=\operatorname{diag}(\delta_1,\ldots,\delta_d)$.
By Theorem~\ref{thm:s2_unique_recoverability}, two input vectors $\boldsymbol x$ and $\boldsymbol x'$ produce the same modulo output vector if and only if $\mathbf H(\boldsymbol x-\boldsymbol x')\in\mathbf P\mathbb Z^d$.
Since $\mathbf H$ is nonsingular, this is equivalent to
\begin{equation}\label{eq:s3_indistinguishable_difference}
\boldsymbol x-\boldsymbol x' \in\mathbf H^{-1}\mathbf P\mathbb Z^d.
\end{equation}
Thus, any two distinct input vectors whose difference belongs to the lattice $\mathbf H^{-1}\mathbf P\mathbb Z^d$ produce the same modulo outputs.
Therefore, if $\mathcal X_q$ is uniquely recoverable, its volume cannot exceed that of one FPD of this lattice.
Otherwise, two distinct input vectors in $\mathcal X_q$ would differ by a nonzero lattice vector, contradicting unique recoverability.

An FPD of the lattice $\mathbf H^{-1}\mathbf P\mathbb Z^d$ has volume $|\det(\mathbf H^{-1}\mathbf P)| =\prod_{j=1}^d\delta_j/|\det(\mathbf H)|$.
From \eqref{eq:s3_gain_condition}, every singular value of $\mathbf H$ is at least one, and therefore $|\det(\mathbf H)|\ge1$.
Together with $\delta_j\le\Delta$ in \eqref{eq:s3_period_constraint}, this gives
\begin{equation}\label{eq:s3_fpd_volume_bound}
\frac{\prod_{j=1}^d\delta_j}{|\det(\mathbf H)|} \le\Delta^d.
\end{equation}
On the other hand, the volume of $\mathcal X_q$ in \eqref{eq:s3_target_region} is $(q\Delta)^d$.
Since $q\ge2$, we have $(q\Delta)^d>\Delta^d$.
Thus, $\mathcal X_q$ has larger volume than an FPD of $\mathbf H^{-1}\mathbf P\mathbb Z^d$, contradicting its unique recoverability.
Therefore, $m=d$ is impossible, and we conclude that $m\ge d+1$.
\end{proof}

\subsection{Minimum Number of Weighted Connections in Precoder}\label{s3_2}

The number of scalar modulo samplers alone does not fully characterize the implementation cost of precoded modulo sampling.
A larger number of weighted connections in the precoder generally increases the complexity of precoding and may lead to higher power consumption and accumulated noise in implementations.
We next establish a lower bound on $\operatorname{nnz}(\mathbf H)$, the number of weighted connections in the precoder, i.e., the number of non-zero entries in matrix $\mathbf H$, required for unique recovery over $\mathcal X_q$.

\begin{lemma}\label{lm:s3_sparsity_lower_bound}
Under \eqref{eq:s3_period_constraint} and \eqref{eq:s3_gain_condition}, if $\mathcal X_q$ is uniquely recoverable, then every column of the precoding matrix $\mathbf H$ must contain at least two nonzero entries.
Consequently,
\begin{equation}\label{eq:s3_sparsity_lower_bound}
\operatorname{nnz}(\mathbf H)\ge 2d.
\end{equation}
\end{lemma}

\begin{proof}
Suppose that for some $1\le i\le d$, the $i$-th column of $\mathbf H$ contains only one nonzero entry $h_{ji}$, located in the $j$-th row for some $1\le j\le m$.
Condition~\eqref{eq:s3_gain_condition} implies $|h_{ji}|\ge1$.

Consider the vector $\boldsymbol v\in\mathbb R^d$ whose $i$-th component is $\delta_j/h_{ji}$ and all other components are zero.
Since $\delta_j\le\Delta$ by \eqref{eq:s3_period_constraint} and $|h_{ji}|\ge1$, we have $|\delta_j/h_{ji}|\le\Delta$.
Therefore, because $q\ge2$, the two distinct input vectors $\boldsymbol x=\boldsymbol v/2$ and $\boldsymbol x'=-\boldsymbol v/2$ both belong to $\mathcal X_q$.

We now show that these two input vectors $\boldsymbol{x}$ and $\boldsymbol{x}'$ produce the same modulo output vector.
For the $j$-th channel, we have $\boldsymbol h_j^\top(\boldsymbol x-\boldsymbol x')=\boldsymbol h_j^\top\boldsymbol v=\delta_j$, so $y_j=y_j'$ by \eqref{eq:s2_general_measurement}.
For every other channel $\ell\ne j$, since the $i$-th column of $\mathbf H$ contains no other nonzero entries and $\boldsymbol v$ has only its $i$-th component nonzero, we have $\boldsymbol h_\ell^\top(\boldsymbol x-\boldsymbol x')=0$, and then $y_\ell=y_\ell'$.
Thus, $\boldsymbol y=\boldsymbol y'$ although $\boldsymbol x\ne\boldsymbol x'$, contradicting the unique recoverability of $\mathcal X_q$.

Hence, every column of $\mathbf H$ must contain at least two nonzero entries.
Since $\mathbf H$ has $d$ columns, $\operatorname{nnz}(\mathbf H)\ge2d$.
\end{proof}

For comparison, we consider conventional multi-channel modulo sampling for scalar signals applied separately to each input component, as described in Subsection~\ref{s2_1}.
In this case, each row of $\mathbf H$ contains exactly one nonzero entry.

\begin{proposition}\label{prop:s3_separable_minimum}
Under \eqref{eq:s3_period_constraint} and \eqref{eq:s3_gain_condition}, if conventional multi-channel modulo sampling is applied separately to each component of an input vector, then unique recovery over $\mathcal X_q$ requires at least $2d$ scalar modulo samplers, and this number is achievable.
\end{proposition}

\begin{proof}
Since each row of $\mathbf H$ contains exactly one nonzero entry, we have $m=\operatorname{nnz}(\mathbf H)\ge2d$ by Lemma~\ref{lm:s3_sparsity_lower_bound}.

To show that $2d$ scalar modulo samplers are sufficient, we assign two samplers to each input component, with dynamic ranges $\Delta$ and $\frac{q}{q+1}\Delta$, following the scalar multi-channel modulo sampling principle \cite{GanLiu2020}.
The corresponding precoding matrix is $\mathbf H=[\mathbf I_d,\mathbf I_d]^\top$, which satisfies both \eqref{eq:s3_period_constraint} and \eqref{eq:s3_gain_condition}.
Since $q$ and $q+1$ are coprime, the smallest positive common multiple of these two dynamic ranges is $q\Delta$.
Therefore, each input component can be uniquely recovered over $[-q\Delta/2,q\Delta/2)$, and $\mathcal X_q$ is uniquely recoverable using $2d$ scalar modulo samplers.
\end{proof}

For $d\ge2$, the lower bound $d+1$ of the number of scalar modulo samplers for general precoding is strictly smaller than $2d$, the number of samplers required when conventional multi-channel modulo sampling is applied separately to each input component.
The next section presents a precoder that simultaneously achieves both lower bounds on the numbers of scalar modulo samplers and weighted connections in the precoder, while making $\mathcal X_q$ a recoverable region.

\section{A Systematic Precoder Achieving Both Fundamental Limits}\label{s4}

In this section, we construct a systematic precoder that achieves both fundamental limits presented in the preceding section and allows exact reconstruction with $O(d)$ arithmetic operations.
We then explain why this precoder achieves the minimum number of modulo sampling channels and reveal its connection to vector remainders and the MD-CRT.

\subsection{Systematic Precoder and Exact Reconstruction}\label{s4_1}

For the recoverable region $\mathcal X_q$ defined in \eqref{eq:s3_target_region}, let
\begin{equation}\label{eq:s4_Q}
Q\triangleq q^d,
\qquad
\boldsymbol a^\top \triangleq \left(q^{d-1},q^{d-2},\ldots,q,1\right).
\end{equation}
We choose the precoding matrix as
\begin{equation}\label{eq:s4_systematic_precoder}
\mathbf H_{\rm sys} =
\begin{pmatrix}
\mathbf I_d\\[1mm]
\boldsymbol a^\top/Q
\end{pmatrix}
\in\mathbb R^{(d+1)\times d},
\end{equation}
and let all $d+1$ scalar modulo samplers use the same dynamic range $\Delta$, i.e., $\delta_j=\Delta$ for all $j$ in Fig.~\ref{fig:adc_framework}.

Since the first $d$ rows of $\mathbf H_{\rm sys}$ form the identity matrix, the first $d$ channels sample the components of the input vector directly, while the last channel samples a linear combination of all these components.
We call \eqref{eq:s4_systematic_precoder} a \emph{systematic precoder}, and refer to the first $d$ channels as the \emph{systematic channels} and the last channel as the \emph{mixing channel}.
For an input vector $\boldsymbol x$, the modulo output vector of the systematic channels and the modulo output of the mixing channel are given, respectively, by
\begin{equation}\label{eq:s4_systematic_measurements}
\boldsymbol r = \mathcal M_\Delta(\boldsymbol x)
\quad \text{and} \quad
w = \mathcal M_\Delta\left(\frac{\boldsymbol a^\top\boldsymbol x}{Q}\right).
\end{equation}

The proposed systematic precoded modulo sampling design satisfies both \eqref{eq:s3_period_constraint} and \eqref{eq:s3_gain_condition} as follows.
All $d+1$ scalar modulo samplers use the same dynamic range $\Delta$, so \eqref{eq:s3_period_constraint} is satisfied.
Moreover, for every $\boldsymbol v\in\mathbb R^d$,
\[
\|\mathbf H_{\rm sys}\boldsymbol v\|_2^2 =\|\boldsymbol v\|_2^2 +\frac{|\boldsymbol a^\top\boldsymbol v|^2}{Q^2} \ge\|\boldsymbol v\|_2^2,
\]
and hence \eqref{eq:s3_gain_condition} is also satisfied.
The design uses exactly $m=d+1$ scalar modulo samplers and $\operatorname{nnz}(\mathbf H_{\rm sys})=2d$ weighted connections in the precoder.
These values reach the fundamental lower bounds established in Section~\ref{s3}.
It remains to show that the resulting modulo outputs $\boldsymbol{r}$ and $w$ uniquely determine every input vector $\boldsymbol{x}$ in $\mathcal X_q$.

\begin{theorem}\label{thm:s4_systematic_unique}
For every integer $q\ge2$, the systematic precoder in \eqref{eq:s4_systematic_precoder} uniquely recovers every input vector in $\mathcal X_q$ using only $d+1$ scalar modulo samplers and $2d$ weighted connections.
Thus, it achieves both fundamental lower bounds in Lemmas~\ref{lm:s3_channel_lower_bound} and \ref{lm:s3_sparsity_lower_bound}.
\end{theorem}

\begin{proof}
Suppose that $\mathcal X_q$ is not uniquely recoverable.
By Theorem~\ref{thm:s2_unique_recoverability}, there exists a nonzero vector $\boldsymbol v=(v_1,\ldots,v_d)^\top\in\mathcal X_q-\mathcal X_q$ such that $\boldsymbol h_j^\top\boldsymbol v\in\Delta\mathbb Z$ for all $j=1,\ldots,d+1$, where $\boldsymbol h_j^\top$ denotes the $j$-th row of $\mathbf H_{\rm sys}$.

Since the first $d$ rows of $\mathbf H_{\rm sys}$ form $\mathbf I_d$, the conditions $\boldsymbol h_i^\top\boldsymbol v\in\Delta\mathbb Z$ for $i=1,\ldots,d$ give $v_i\in\Delta\mathbb Z$.
Thus, we can write $v_i=\Delta z_i$ for some integers $z_i$, $i=1,\ldots,d$.
Moreover, since $\boldsymbol v\in\mathcal X_q-\mathcal X_q=(-q\Delta,q\Delta)^d$, we have $|z_i|<q$ for every $i=1,\ldots,d$.

For the mixing channel, the condition $\boldsymbol h_{d+1}^\top\boldsymbol v\in\Delta\mathbb Z$ gives $\boldsymbol a^\top\boldsymbol v/Q\in\Delta\mathbb Z$.
Substituting $v_i=\Delta z_i$ and using the definitions of $\boldsymbol a$ and $Q$ in \eqref{eq:s4_Q}, we obtain
\[
q^{d-1}z_1+q^{d-2}z_2+\cdots+qz_{d-1}+z_d
\equiv0\pmod{q^d}.
\]
The congruence above means that $q^{d-1}z_1+q^{d-2}z_2+\cdots+qz_{d-1}+z_d$ is an integer multiple of $q^d$, and hence also a multiple of $q$.
Since $q^{d-1}z_1+q^{d-2}z_2+\cdots+qz_{d-1}$ is already a multiple of $q$, $z_d$ must also be a multiple of $q$.
Together with $|z_d|<q$, this gives $z_d=0$. 
Substituting $z_d=0$ back into the congruence and applying the same argument successively gives $z_{d-1}=z_{d-2}=\cdots=z_1=0$.

Hence, $\boldsymbol v=\boldsymbol 0$, contradicting the assumption that $\boldsymbol v$ is nonzero.
Therefore, $\mathcal X_q$ is uniquely recoverable, and the proposed systematic precoder achieves both fundamental lower bounds.
\end{proof}

We next present an explicit algorithm that reconstructs the input vector $\boldsymbol x$ from the modulo outputs $\boldsymbol r$ and $w$ using $O(d)$ arithmetic operations.
The systematic channels provide $\boldsymbol r=\mathcal M_\Delta(\boldsymbol x)$, so the input vector can be written uniquely as $\boldsymbol x=\boldsymbol r+\Delta\boldsymbol n$, where $\boldsymbol n\in\mathbb Z^d$ is the \emph{folding integer vector}.
Recovering $\boldsymbol x$ therefore reduces to determining $\boldsymbol n$ from the known recoverable region $\mathcal X_q$ and the modulo outputs $\boldsymbol r$ and $w$.

We first use the modulo output vector $\boldsymbol r$ of the systematic channels and the known recoverable region $\mathcal X_q$ to express the folding integer vector $\boldsymbol n$ as the sum of a known integer vector and an unknown integer vector.
For each input component, since $x_i=r_i+\Delta n_i$ and $x_i\in[-q\Delta/2,q\Delta/2)$, we have
\[
-\frac{q}{2}-\frac{r_i}{\Delta}
\le n_i <
\frac{q}{2}-\frac{r_i}{\Delta}.
\]
This half open and half closed interval has length $q$ and therefore contains exactly $q$ integers.
Let
\begin{equation}\label{eq:s4_ci}
c_i=\left\lceil-\frac{q}{2}-\frac{r_i}{\Delta}\right\rceil,
\qquad 1\le i\le d.
\end{equation}
Then every possible value of $n_i$ can be written uniquely as $n_i=c_i+u_i$, where $u_i\in\{0,1,\ldots,q-1\}$.
Let $\boldsymbol c=(c_1,\ldots,c_d)^\top$ and $\boldsymbol u=(u_1,\ldots,u_d)^\top$.
Then
\begin{equation}\label{eq:s4_n_c_u}
\boldsymbol n=\boldsymbol c+\boldsymbol u,
\qquad
\boldsymbol u\in\{0,1,\ldots,q-1\}^d.
\end{equation}
Since $\boldsymbol c$ is known from $\boldsymbol r$, recovering $\boldsymbol n$ reduces to determining $\boldsymbol u$.

We next use the modulo outputs $\boldsymbol r$ and $w$ to determine $\boldsymbol u$.
Although the scalar modulo samplers use the centered modulo operation, the digital processing below uses nonnegative remainders.
For $L>0$, define $\langle z\rangle_L=z-L\lfloor z/L\rfloor\in[0,L)$.
When $z$ and $L$ are integers, $\langle z\rangle_L$ is the usual nonnegative integer remainder of $z$ modulo $L$.
From the known modulo outputs $\boldsymbol r$ and $w$, the digital processor computes
\begin{equation}\label{eq:s4_scalar_remainder}
t=\left\langle
\frac{Qw-\boldsymbol a^\top\boldsymbol r}{\Delta}
\right\rangle_Q.
\end{equation}
Recall from \eqref{eq:s4_systematic_measurements} that $w=\boldsymbol a^\top\boldsymbol x/Q-\Delta\ell$ for some integer $\ell$.
Using $\boldsymbol x=\boldsymbol r+\Delta\boldsymbol n$, we obtain
\[
\frac{Qw-\boldsymbol a^\top\boldsymbol r}{\Delta} =\boldsymbol a^\top\boldsymbol n-Q\ell \in \mathbb Z. 
\]
Therefore, the computed value $t$ is an integer and satisfies
\begin{equation}\label{eq:s4_folding_remainder}
t=\left\langle\boldsymbol a^\top\boldsymbol n\right\rangle_Q.
\end{equation}

Since $\boldsymbol c$ can be computed from $\boldsymbol r$ using \eqref{eq:s4_ci}, the digital processor then computes
\begin{equation}\label{eq:s4_baseq_integer}
T=\left\langle t-\boldsymbol a^\top\boldsymbol c\right\rangle_Q.
\end{equation}
Using \eqref{eq:s4_n_c_u} and \eqref{eq:s4_folding_remainder}, we have
$T=\left\langle\boldsymbol a^\top\boldsymbol u\right\rangle_Q$.
By the definition of $\boldsymbol a$ in \eqref{eq:s4_Q},
\[
\boldsymbol a^\top\boldsymbol u
=q^{d-1}u_1+q^{d-2}u_2+\cdots+qu_{d-1}+u_d.
\]
Since $0\le u_i\le q-1$ for every $i=1,\ldots,d$, we have $0\le\boldsymbol a^\top\boldsymbol u\le q^d-1=Q-1$.
Hence, $\langle\boldsymbol a^\top\boldsymbol u\rangle_Q =\boldsymbol a^\top\boldsymbol u$, and
\begin{equation}\label{eq:s4_baseq_expansion}
T=q^{d-1}u_1+q^{d-2}u_2+\cdots+qu_{d-1}+u_d.
\end{equation}
Thus, $u_1,\ldots,u_d$ are exactly the base-$q$ digits of the integer $T$.
We recover $\boldsymbol u$ by extracting these digits, and then obtain the folding integer vector $\widehat{\boldsymbol n}=\boldsymbol c+\boldsymbol u$ and the input vector $\widehat{\boldsymbol x}=\boldsymbol r+\Delta\widehat{\boldsymbol n}$.

For a given $\boldsymbol r$, every possible folding integer vector $\boldsymbol n$ consistent with $\mathcal X_q$ corresponds to a unique vector $\boldsymbol u\in\{0,1,\ldots,q-1\}^d$ through \eqref{eq:s4_n_c_u}.
By \eqref{eq:s4_baseq_expansion}, these $q^d$ possible vectors $\boldsymbol u$ correspond to $Q=q^d$ distinct integer values of $T$.
Thus, the computed $T$ uniquely determines $\boldsymbol u$ and hence the correct folding integer vector $\boldsymbol n$.
Therefore, for every input vector $\boldsymbol x\in\mathcal X_q$, the proposed algorithm guarantees $\widehat{\boldsymbol n}=\boldsymbol n$ and $\widehat{\boldsymbol x}=\boldsymbol x$ using the modulo outputs before quantization.
Reconstruction in the presence of bounded errors is considered in Section~\ref{s5}.

The reconstruction has linear complexity in terms of the input dimension $d$.
Computing $\boldsymbol c$, evaluating the inner products needed to obtain $t$ and $T$, and extracting the $d$ base-$q$ digits of $T$ each requires $O(d)$ arithmetic operations.
Recovering $\widehat{\boldsymbol n}$ and $\widehat{\boldsymbol x}$ also requires $O(d)$ operations.
Thus, the overall digital reconstruction complexity is $O(d)$.

The proposed systematic precoder in \eqref{eq:s4_systematic_precoder} is one possible construction that achieves both fundamental lower bounds of the numbers of scalar modulo samplers and the weighted connections.
For other integer choices of $\boldsymbol a$ and $Q$, the same processing can still compute the integer remainder $t=\langle\boldsymbol a^\top\boldsymbol n\rangle_Q$ from the modulo outputs.
Whether such a design achieves unique recovery over $\mathcal X_q$ depends on whether $t$ uniquely determines the folding integer vector $\boldsymbol n$ for the given $\boldsymbol r$.
The method for recovering $\boldsymbol n$ from $t$ depends on the particular choice of $\boldsymbol a$ and $Q$ and does not have to follow the base-$q$ digit extraction used above.

\subsection{Vector Remainder Interpretation of the Mixing Channel}\label{s4_2}

The preceding subsection gives one choice of $\boldsymbol a$ and $Q$ together with an explicit reconstruction algorithm.
To understand why this choice works and how other choices may be made, we examine what the integer remainder in \eqref{eq:s4_scalar_remainder} tells us about the folding integer vector $\boldsymbol n$, by using a more general setup and better seeing the insights below.
For any integer vector $\boldsymbol v\in\mathbb Z^d$, we write $t(\boldsymbol v)=\langle\boldsymbol a^\top\boldsymbol v\rangle_Q$ and call it the integer remainder of $\boldsymbol v$, where $\boldsymbol a$ and $Q$ are all integer-valued and chosen according to the systematic precoder under consideration.
In particular, the integer remainder $t$ computed in \eqref{eq:s4_scalar_remainder} is $t(\boldsymbol n)$ as shown in \eqref{eq:s4_folding_remainder}, where $\boldsymbol n$ is the folding integer vector of the input vector $\boldsymbol{x}$.

We first show that, for the choice of $\boldsymbol a$ and $Q$ in \eqref{eq:s4_Q}, the integer remainder $t(\boldsymbol n)$ determines a vector remainder of the folding integer vector $\boldsymbol n$ modulo an integer matrix.
Two integer vectors $\boldsymbol v,\boldsymbol v'\in\mathbb Z^d$ produce the same integer remainder, i.e., $t(\boldsymbol v)=t(\boldsymbol v')$, if and only if $\boldsymbol a^\top(\boldsymbol v-\boldsymbol v')\equiv0\pmod Q$.
Thus, any two integer vectors with the same integer remainder differ by a vector in
\[
\mathcal K=
\left\{
\boldsymbol v\in\mathbb Z^d:
\boldsymbol a^\top\boldsymbol v\equiv0\pmod Q
\right\}.
\]
Since $\mathcal K$ is defined by a linear congruence and satisfies $Q\mathbb Z^d\subseteq\mathcal K\subseteq\mathbb Z^d$, it is a full-rank integer lattice, called the kernel lattice \cite{DucasEspitauPostlethwaite2023}.
For the folding integer vector $\boldsymbol n$, all integer vectors $\boldsymbol v$ satisfying $t(\boldsymbol v)=t(\boldsymbol n)$ form the set $\boldsymbol n+\mathcal K$, which is a coset of the kernel lattice $\mathcal K$.
Since the last entry of $\boldsymbol a$ in \eqref{eq:s4_Q} is $1$, the integer remainder $t(\boldsymbol v)$ can take every value in $\{0,1,\ldots,Q-1\}$ as $\boldsymbol v$ varies over $\mathbb Z^d$.
Since each value of $t(\boldsymbol v)$ corresponds to a distinct coset of $\mathcal K$, there are exactly $Q$ distinct cosets of $\mathcal K$ in $\mathbb Z^d$.

As we can see below, a generator matrix of the kernel lattice $\mathcal K$ is given by
\[
\mathbf M_1=
\begin{pmatrix}
q & -1 & 0 & \cdots & 0\\
0 & q & -1 & \ddots & \vdots\\
\vdots & \ddots & \ddots & \ddots & 0\\
0 & \cdots & 0 & q & -1\\
0 & \cdots & \cdots & 0 & q
\end{pmatrix}.
\]
By the definition of $\boldsymbol a$ in \eqref{eq:s4_Q}, we have $\boldsymbol a^\top\mathbf M_1=(Q,0,\ldots,0)$.
Thus, every vector in $\mathbf M_1\mathbb Z^d$ belongs to $\mathcal K$, i.e., $\mathbf M_1\mathbb Z^d\subseteq\mathcal K$.
Moreover, since $|\det(\mathbf M_1)|=q^d=Q$, the lattice $\mathbf M_1\mathbb Z^d$ has exactly $Q$ distinct cosets in $\mathbb Z^d$.
As $\mathcal K$ also has exactly $Q$ distinct cosets, the inclusion must be an equality, i.e., $\mathcal K=\mathbf M_1\mathbb Z^d$.
Therefore, the integer remainder $t(\boldsymbol n)$ determines the coset $\boldsymbol n+\mathbf M_1\mathbb Z^d$, or equivalently, the vector remainder of $\boldsymbol n$ modulo $\mathbf M_1$.

We next explain why the vector remainder of $\boldsymbol n$ modulo $\mathbf M_1$, which is determined by the integer remainder $t(\boldsymbol n)$, is sufficient to recover the folding integer vector $\boldsymbol n$.
For a given $\boldsymbol r$, let $\mathcal F_{\boldsymbol r}=\boldsymbol c+\{0,1,\ldots,q-1\}^d$ denote the set of all possible folding integer vectors, as given by \eqref{eq:s4_n_c_u}.
The known $\boldsymbol r$ restricts $\boldsymbol n$ in set $\mathcal F_{\boldsymbol r}$, while the integer remainder $t(\boldsymbol n)$ determines the coset of $\mathbf M_1\mathbb Z^d$ containing $\boldsymbol n$.
Thus, recovering $\boldsymbol n$ amounts to finding the vector in $\mathcal F_{\boldsymbol r}$ that belongs to this coset.

The matrix $\mathbf M_1$ guarantees that the intersection of $\mathcal F_{\boldsymbol r}$ with each coset of $\mathbf M_1\mathbb Z^d$ contains exactly one vector.
To prove this, suppose that two distinct vectors $\boldsymbol v,\boldsymbol v'\in\mathcal F_{\boldsymbol r}$ belong to the same coset of $\mathbf M_1\mathbb Z^d$.
Then their difference can be written as $\boldsymbol v-\boldsymbol v'=\mathbf M_1\boldsymbol z$ for some nonzero integer vector $\boldsymbol z\in\mathbb Z^d$.
Since both vectors $\boldsymbol v$ and $\boldsymbol v'$ belong to $\mathcal F_{\boldsymbol r}$, we have $|v_i-v_i'|\le q-1$ for every $i=1,\ldots,d$.
On the other hand, since $\boldsymbol v-\boldsymbol v'=\mathbf M_1\boldsymbol z$, its last component satisfies $v_d-v_d'=qz_d$.
Together with $|v_d-v_d'|\le q-1$, this gives $z_d=0$.
Moving upward through the rows of $\mathbf M_1$, the same argument successively gives $z_{d-1}=\cdots=z_1=0$.
This contradicts the assumption that $\boldsymbol z$ is nonzero, and therefore shows that each coset contains at most one vector from $\mathcal F_{\boldsymbol r}$.
Since $\mathcal F_{\boldsymbol r}$ contains exactly $Q=q^d$ vectors and there are exactly $Q$ distinct cosets of $\mathbf M_1\mathbb Z^d$ in $\mathbb Z^d$, each coset must also contain at least one vector from $\mathcal F_{\boldsymbol r}$.
Consequently, the integer remainder $t(\boldsymbol n)$, together with the known $\boldsymbol r$, uniquely determines the folding integer vector $\boldsymbol n$ and hence the input vector $\boldsymbol x$.

We next consider how to choose other integer values of $\boldsymbol a$ and $Q$ so that $\mathcal X_q$ is uniquely recoverable.
For a given $\boldsymbol r$, unique recovery over $\mathcal X_q$ requires the $q^d$ possible folding integer vectors $\boldsymbol v\in\mathcal F_{\boldsymbol r}$ to produce different integer remainders $t(\boldsymbol v)$.
Since $t(\boldsymbol v)$ is computed modulo $Q$, it can take at most $Q$ distinct values.
We focus on $Q=q^d$, so the $q^d$ possible folding integer vectors must produce all $Q$ integer remainders.
Thus, the corresponding kernel lattice $\mathcal K$ must have exactly $Q$ distinct cosets, and its generator matrix $\mathbf M$ must satisfy $|\det(\mathbf M)|=Q=q^d$.
The integer remainder $t(\boldsymbol n)$ then determines a vector remainder of $\boldsymbol n$ modulo $\mathbf M$.
For exact recovery, this vector remainder must uniquely determine $\boldsymbol n$ within $\mathcal F_{\boldsymbol r}$.

To illustrate the design requirements above, we examine whether a diagonal integer matrix can serve as a generator matrix of the kernel lattice $\mathcal K$ for some choice of $\boldsymbol a$ and $Q=q^d$.
Suppose that $\mathbf M=\operatorname{diag}(m_1,\ldots,m_d)$, with positive diagonal entries $m_i$ and $\det(\mathbf M)=Q=q^d$, is such a generator matrix.
Then the integer remainder $t(\boldsymbol n)$ determines the vector remainder of $\boldsymbol n$ modulo $\mathbf M$.
For this vector remainder to uniquely determine $\boldsymbol n$ within $\mathcal F_{\boldsymbol r}$, we must have $m_i\ge q$ for every $i=1,\ldots,d$.
Otherwise, the vector $\boldsymbol c$ and the vector obtained by adding $m_i$ to the $i$-th component of $\boldsymbol c$ while leaving all other components unchanged would both belong to $\mathcal F_{\boldsymbol r}$ and have the same vector remainder modulo $\mathbf M$.
Since $\prod_{i=1}^d m_i=q^d$, we must have $m_i=q$ for all $i$, which implies $\mathbf M=q\mathbf I_d$.
However, for $d>1$, $q\mathbf I_d$ cannot be a generator matrix of the kernel lattice corresponding to any choice of $\boldsymbol a$ and $Q$ \cite{PazSchnorr1987}.
Thus, no diagonal matrix with determinant $q^d$ can serve as the generator matrix of a kernel lattice that enables exact recovery over $\mathcal X_q$ with a single mixing channel, whereas our non-diagonal matrix $\mathbf M_1$ can.

Interestingly, the matrix $\mathbf M_1$ also belongs to a family of pairwise co-prime integer matrices constructed in our previous paper \cite{GuoXia2025}.
For $d\ge2$, define
\begin{equation}\label{eq:s4_family_D}
\mathbf D=
\begin{pmatrix}
q & -1 & 0 & \cdots & 0\\
0 & q & -1 & \ddots & \vdots\\
\vdots & \ddots & \ddots & \ddots & 0\\
0 & \cdots & 0 & q & -1\\
1 & 0 & \cdots & 0 & q
\end{pmatrix}.
\end{equation}
The $d$ matrices $\mathbf M_1,\ldots,\mathbf M_d$ are obtained from $\mathbf D$ by setting one of its nonzero off-diagonal entries to zero.
Specifically, $\mathbf M_1$ is obtained by replacing the $(d,1)$ entry by zero, while $\mathbf M_j$, for $j=2,\ldots,d$, is obtained by replacing the $(j-1,j)$ entry by zero.
As shown in \cite{GuoXia2025}, each $\mathbf M_j$ satisfies $|\det(\mathbf M_j)|=q^d=Q$.

Each of the remaining matrices $\mathbf M_2,\ldots,\mathbf M_d$ can also be used to uniquely recover $\boldsymbol n$ with a single mixing channel.
To obtain the corresponding mixing channels, define
\begin{equation}\label{eq:s4_family_A}
\mathbf A=
\begin{pmatrix}
q^{d-1} & q^{d-2} & \cdots & q & 1\\
-1 & q^{d-1} & \cdots & q^2 & q\\
-q & -1 & \ddots & \vdots & q^2\\
\vdots & \ddots & \ddots & q^{d-1} & q^{d-2}\\
-q^{d-2} & \cdots & -q & -1 & q^{d-1}
\end{pmatrix},
\end{equation}
and let $\boldsymbol a_j^\top$ denote its $j$-th row vector.
For each $j=1,\ldots,d$, we write $t_j(\boldsymbol v)=\langle\boldsymbol a_j^\top\boldsymbol v\rangle_Q$ for any integer vector $\boldsymbol v\in\mathbb Z^d$.
Since $|\det(\mathbf M_j)|=Q$ and $\boldsymbol a_j$ contains an entry equal to $1$ or $-1$, the same argument used for $\mathbf M_1$ shows that the integer remainder $t_j(\boldsymbol n)$ determines the vector remainder of the folding integer vector $\boldsymbol n$ modulo $\mathbf M_j$.
Moreover, by the same argument as for $\mathbf M_1$, each coset of $\mathbf M_j\mathbb Z^d$ contains exactly one vector from $\mathcal F_{\boldsymbol r}$.
Therefore, for each systematic precoder
\begin{equation}\label{eq:s4_family_systematic}
\mathbf H_{{\rm sys},j}=
\begin{pmatrix}
\mathbf I_d\\[1mm]
\boldsymbol a_j^\top/Q
\end{pmatrix},
\qquad j=1,\ldots,d,
\end{equation}
$\mathcal X_q$ is uniquely recoverable.
The precoder in \eqref{eq:s4_systematic_precoder} corresponds to $j=1$.

The discussion above focuses on systematic precoders with a single mixing channel and uses $\mathcal X_q$ as the recoverable region.
For recoverable regions of different sizes or shapes, the sets $\mathcal F_{\boldsymbol r}$ of possible folding integer vectors may be different, but the same design requirement still applies: for each given $\boldsymbol r$, different folding integer vectors $\boldsymbol{v}$ in $\mathcal F_{\boldsymbol r}$ must produce different integer remainders $t(\boldsymbol v)$.
As we will show in Section~\ref{s5}, using multiple mixing channels can further improve robustness to errors.
This vector remainder interpretation also allows us to combine the single-channel constructions above through the MD-CRT, as illustrated next.

If all the $d$ mixing channels are used, the precoding matrix becomes
\begin{equation}\label{eq:s4_full_family_precoder}
\mathbf H_{\rm fam} =
\begin{pmatrix}
\mathbf I_d\\[1mm]
\mathbf A/Q
\end{pmatrix}.
\end{equation}
As in \eqref{eq:s4_scalar_remainder}, the modulo output vector $\boldsymbol r$ of the systematic channels and the modulo output of the $j$-th mixing channel jointly determine the integer remainder $t_j(\boldsymbol n)$, which in turn determines the vector remainder of the folding integer vector $\boldsymbol n$ modulo $\mathbf M_j$.
This vector remainder can be computed using the algorithms in \cite{Bradley1971}.
Thus, the $d$ mixing channels provide $d$ vector remainders of the same folding integer vector $\boldsymbol n$, which can be combined using the MD-CRT \cite{MD1,MD2,gMDCRT,GuoXia2026,LiSunLiaoXia2026MD,LiSunLiaoXia2026}.

By the relation between $\boldsymbol a_j$ and $\mathbf M_j$ established above, we have $\bigcap_{j=1}^d\mathbf M_j\mathbb Z^d = \left\{ \boldsymbol v\in\mathbb Z^d: \mathbf A\boldsymbol v \equiv\boldsymbol 0\pmod{Q\mathbf I_d} \right\}$.
From \eqref{eq:s4_family_D} and \eqref{eq:s4_family_A}, we have $\mathbf D\mathbf A=(Q+1)\mathbf I_d$.
Thus, if $\mathbf A\boldsymbol v\equiv\boldsymbol 0 \pmod{Q\mathbf I_d}$, then $(Q+1)\boldsymbol v\equiv\boldsymbol 0 \pmod{Q\mathbf I_d}$, which implies $\boldsymbol v\in Q\mathbb Z^d$ and then gives $\bigcap_{j=1}^d\mathbf M_j\mathbb Z^d \subseteq Q\mathbf I_d\mathbb Z^d$.
The reverse inclusion is immediate.
Therefore, $\bigcap_{j=1}^d\mathbf M_j\mathbb Z^d=Q\mathbf I_d\mathbb Z^d$.
Hence, $Q\mathbf I_d$ is a least common right multiple (lcrm) of $\mathbf M_1,\ldots,\mathbf M_d$.
A similar argument can also be used to prove Conjecture~1 in \cite{GuoXia2025} for arbitrary matrix dimensions.
These vector remainders jointly determine the vector remainder of the folding integer vector $\boldsymbol n$ modulo $Q\mathbf I_d$ by MD-CRT.
For a given $\boldsymbol r$, the recoverable region $\mathcal X_Q$ restricts each component of $\boldsymbol n$ to $Q$ consecutive integer values.
Therefore, knowing $\boldsymbol n$ modulo $Q\mathbf I_d$ uniquely determines $\boldsymbol n$, and the input vector follows from $\boldsymbol x=\boldsymbol r+\Delta\boldsymbol n$.
Hence, $\mathcal X_Q$ is uniquely recoverable, with the recoverable range of each input component enlarged to $Q=q^d$ times the dynamic range $\Delta$ of scalar modulo samplers.

\section{Robustness of Systematic Precoded Modulo Sampling}\label{s5}

In this section, we study the robustness of systematic precoded modulo sampling to bounded errors in the modulo outputs.
These errors may arise from quantization after modulo sampling or noise included in signals before modulo sampling, and our analysis does not assume a particular quantization scheme or error distribution.

\subsection{Error Propagation and Robust Recovery Condition}\label{s5_1}

Consider a systematic precoder with $k$ mixing channels, and let all scalar modulo samplers use the same dynamic range $\Delta$, i.e., $\delta_j=\Delta$ for $j=1,2,\ldots,d+k$.
For $j=1,\ldots,k$, the $(d+j)$-th row vector of the precoding matrix $\mathbf{H}$, corresponding to the $j$-th mixing channel, is $\boldsymbol s_j^\top/Q_j$, where $\boldsymbol s_j\in\mathbb Z^d$ and $Q_j$ is a positive integer.
Let $\boldsymbol w=(w_1,\ldots,w_k)^\top$ denote the modulo output vector of the $k$ mixing channels, where $w_j=\mathcal M_\Delta(\boldsymbol s_j^\top\boldsymbol x/Q_j)$.
We denote the noisy modulo output vectors of the systematic and mixing channels by $\widetilde{\boldsymbol r}$ and $\widetilde{\boldsymbol w}$, respectively, as
\begin{equation}\label{eq:s5_practical_measurements}
\widetilde{\boldsymbol r}=\boldsymbol r+\boldsymbol e_r,
\qquad
\widetilde{\boldsymbol w}=\boldsymbol w+\boldsymbol e_w,
\end{equation}
where $\boldsymbol e_r$ and $\boldsymbol e_w$ denote the total deviations of the noisy modulo outputs from their true values, which may include the effects of signal noise and quantization errors before and after the modulo operations.
We assume that these deviations satisfy $\|\boldsymbol e_r\|_\infty\le\epsilon_r$ and $|e_{w,j}|\le\epsilon_{w,j}$ for $j=1,\ldots,k$.
Note that if only quantization errors are considered and the quantization level is high enough, these error upper bounds may be satisfied as we shall see in more detailed examples later.
The common remainder error bound $\epsilon_r$ for the systematic channels controls the worst-case reconstruction accuracy once the folding integer vector is correctly recovered.
We allow different error bounds $\epsilon_{w,j}$ for the mixing channels to accommodate different sampling accuracies.

Following the digital processing in \eqref{eq:s4_scalar_remainder}, the digital processor uses the noisy modulo output vector $\widetilde{\boldsymbol r}$ of systematic channels and the noisy modulo output $\widetilde w_j$ of the $j$-th mixing channel to compute
\begin{equation}\label{eq:s5_noisy_remainder}
\widetilde t_j = \left\langle \frac{Q_j\widetilde w_j -\boldsymbol s_j^\top\widetilde{\boldsymbol r}}{\Delta} \right\rangle_{Q_j}.
\end{equation}
To relate $\widetilde t_j$ to the folding integer vector $\boldsymbol n$, recall that $w_j=\boldsymbol s_j^\top\boldsymbol x/Q_j-\Delta\ell_j$ for some integer $\ell_j$.
Using \eqref{eq:s5_practical_measurements} and $\boldsymbol x=\boldsymbol r+\Delta\boldsymbol n$, we obtain
\[
\frac{Q_j\widetilde w_j -\boldsymbol s_j^\top\widetilde{\boldsymbol r}}{\Delta} = \boldsymbol s_j^\top\boldsymbol n-Q_j\ell_j +\frac{Q_je_{w,j}-\boldsymbol s_j^\top\boldsymbol e_r}{\Delta}.
\]
Let $\eta_j=e_{w,j}-\boldsymbol s_j^\top\boldsymbol e_r/Q_j$.
Since $Q_j\ell_j$ is an integer multiple of $Q_j$, we obtain
\[
\widetilde t_j =\left\langle \boldsymbol s_j^\top\boldsymbol n +\frac{Q_j\eta_j}{\Delta} \right\rangle_{Q_j}.
\]
Under the error bounds stated above, we have
\begin{equation}\label{eq:s5_error_bound}
\left|\frac{Q_j\eta_j}{\Delta}\right| \le\tau_j \triangleq \frac{Q_j\epsilon_{w,j}+\|\boldsymbol s_j\|_1\epsilon_r}{\Delta}.
\end{equation}

Given the known recoverable region, our goal is to recover the correct folding integer vector $\boldsymbol n$ from the noisy observations $\widetilde t_1,\ldots,\widetilde t_k$ despite the errors.
Once $\boldsymbol n$ is correctly recovered, we reconstruct $\widehat{\boldsymbol x}=\widetilde{\boldsymbol r}+\Delta\boldsymbol n$.
Using $\boldsymbol x=\boldsymbol r+\Delta\boldsymbol n$ and \eqref{eq:s5_practical_measurements}, we obtain
\begin{equation}\label{eq:s5_final_accuracy}
\|\widehat{\boldsymbol x}-\boldsymbol x\|_\infty =\|\boldsymbol e_r\|_\infty\le\epsilon_r.
\end{equation}
Thus, once the folding integer vector $\boldsymbol{n}$ is correctly recovered, the final reconstruction error bound is determined solely by the remainder error bound of the systematic channels.

We next give a sufficient condition for recovering the correct folding integer vector $\boldsymbol n$ from the noisy observations $\widetilde t_1,\ldots,\widetilde t_k$.
For a recoverable region $\mathcal X \subseteq \mathbb R^d$, let
\[
\mathcal F(\mathcal X) = \left\{ \left\lfloor \frac{\boldsymbol x}{\Delta}+\frac12 \right\rfloor: \boldsymbol x\in\mathcal X \right\}
\]
denote the set of all possible folding integer vectors of inputs in $\mathcal X$, where the floor operation is componentwise.
Unlike $\mathcal F_{\boldsymbol r}$ in Subsection~\ref{s4_2}, which is defined for a given modulo output vector $\boldsymbol r$ of systematic channels, this set includes the folding integer vectors corresponding to all possible modulo output vectors of systematic channels.
Following the notation in Subsection~\ref{s4_2}, for any integer vector $\boldsymbol v\in\mathbb Z^d$, the integer remainder associated with the $j$-th mixing channel is
\begin{equation}\label{eq:s5_ideal_digital_values}
t_j(\boldsymbol v)=\left\langle\boldsymbol s_j^\top\boldsymbol v\right\rangle_{Q_j},
\qquad j=1,\ldots,k.
\end{equation}
In particular, $t_j(\boldsymbol n)$ is the integer remainder of the actual folding integer vector $\boldsymbol n$, whereas $\widetilde t_j$ in \eqref{eq:s5_noisy_remainder} is the corresponding noisy observation.
Thus, every possible folding integer vector $\boldsymbol{v}$ in $\mathcal F(\mathcal X)$ is associated with a tuple of $k$ integer remainders $t_j(\boldsymbol v)$ in \eqref{eq:s5_ideal_digital_values}.

To be able to recover the correct folding integer vector $\boldsymbol n$ uniquely, one wants to ask whether it is sufficient to distinguish its tuple of integer remainders $t_1(\boldsymbol n),\ldots,t_k(\boldsymbol n)$ from those of all other folding integer vectors in $\mathcal F(\mathcal X)$ using the noisy observations $\widetilde t_1,\ldots,\widetilde t_k$.
To be sufficient, it requires the sets of possible noisy observations corresponding to different folding integer vectors in $\mathcal F(\mathcal X)$ to be disjoint.
Following the minimum-distance decoding principle in coding theory, it is sufficient that, for any two distinct folding integer vectors $\boldsymbol v,\boldsymbol v'\in\mathcal F(\mathcal X)$, there exists some $j$ such that the distance between $t_j(\boldsymbol v)$ and $t_j(\boldsymbol v')$, measured modulo $Q_j$, exceeds twice the corresponding error bound $\tau_j$.

Since the error in \eqref{eq:s5_noisy_remainder} is added before taking modulo $Q_j$, the separation between integer remainders must also be measured modulo $Q_j$.
We therefore use the Lee distance, defined for $a,b\in\mathbb R$ as
\begin{equation}\label{eq:s5_lee_distance}
d_{L,Q_j}(a,b) = \min_{\ell\in\mathbb Z}|a-b-\ell Q_j|.
\end{equation}
This directly gives the following sufficient condition for robust recovery.

\begin{theorem}\label{thm:s5_robust_condition}
For a recoverable region $\mathcal X \subseteq \mathbb R^d$, the correct folding integer vector $\boldsymbol n$ can be uniquely recovered from $\widetilde t_1,\ldots,\widetilde t_k$ if, for every two distinct $\boldsymbol v,\boldsymbol v'\in\mathcal F(\mathcal X)$, there exists at least one $j\in\{1,\ldots,k\}$ such that
\begin{equation}\label{eq:s5_robust_condition}
d_{L,Q_j}\left(t_j(\boldsymbol v),t_j(\boldsymbol v')\right) >2\tau_j.
\end{equation}
A simpler but more restrictive sufficient condition is
\begin{equation}\label{eq:s5_uniform_robust_condition}
2\max_{1\le j\le k}\tau_j <
\min_{\substack{\boldsymbol v,\boldsymbol v'\in\mathcal F(\mathcal X)\\\boldsymbol v\ne\boldsymbol v'}}
\max_{1\le j\le k} d_{L,Q_j}\left(t_j(\boldsymbol v),t_j(\boldsymbol v')\right).
\end{equation}
\end{theorem}

\begin{proof}
Let $\boldsymbol n\in\mathcal F(\mathcal X)$ be the true folding integer vector.
By \eqref{eq:s5_noisy_remainder} and \eqref{eq:s5_error_bound}, we have $d_{L,Q_j}(\widetilde t_j,t_j(\boldsymbol n))\le\tau_j$ for every $j$.
Suppose that another vector $\boldsymbol v\in\mathcal F(\mathcal X)$, with $\boldsymbol v\ne\boldsymbol n$, also satisfies $d_{L,Q_j}(\widetilde t_j,t_j(\boldsymbol v))\le\tau_j$ for every $j$.
By the triangle inequality, $d_{L,Q_j}(t_j(\boldsymbol n),t_j(\boldsymbol v))\le2\tau_j$, for $j=1,\ldots,k$.
This contradicts \eqref{eq:s5_robust_condition}.
Thus, for the given noisy observations $\widetilde t_1,\ldots,\widetilde t_k$, $\boldsymbol n$ is the unique folding integer vector in $\mathcal F(\mathcal X)$ whose integer remainders satisfy $d_{L,Q_j}(\widetilde t_j,t_j(\boldsymbol n))\le\tau_j$ for all $j$.
Finally, since $\tau_j\le\max_{1\le\ell\le k}\tau_\ell$ for every $j$, \eqref{eq:s5_uniform_robust_condition} implies \eqref{eq:s5_robust_condition}.
\end{proof}

\subsection{Analytical Analyses of the Robustness for Different Numbers of Mixing Channels}\label{s5_2}

We use three systematic precoders with one, $d$, and $d+1$ mixing channels as analytical case studies to examine how the number of mixing channels affects robustness.
Assume that all the scalar modulo samplers in the three precoded modulo samplings use the same dynamic range $\Delta$, and all the three precoders have the same recoverable region $\mathcal X_Q$, where $Q=q^d$, $d\ge2$, and $q\ge3$ is odd.
We keep the remainder error bound $\epsilon_r$ of systematic channels fixed to maintain the same worst-case reconstruction accuracy as in \eqref{eq:s5_final_accuracy} and compare the tolerable output error bound of the mixing channels.
For this comparison, we assume a common output error bound $\epsilon_w$ for all mixing channels, i.e., $\epsilon_{w,j}=\epsilon_w$ for $j=1,\ldots,k$.
For the precoder with $k$ mixing channels, we denote a sufficient error bound threshold for $\epsilon_w$ by $\bar\epsilon_w^{(k)}$, i.e., when $\epsilon_w<\bar\epsilon_w^{(k)}$, correct recovery of the folding integer vector is guaranteed, and the reconstruction error is bounded by $\epsilon_r$ as in \eqref{eq:s5_final_accuracy}.

First, consider a systematic precoder with a single mixing channel.
By replacing $q$ with $Q$ in \eqref{eq:s4_systematic_precoder}, we obtain a precoder that uniquely recovers $\mathcal X_Q$.
The corresponding row vector of the mixing channel is $\boldsymbol a_{\rm one}^\top/Q^d$, where $\boldsymbol a_{\rm one}^\top=(Q^{d-1},Q^{d-2},\ldots,Q,1)$ and $\|\boldsymbol a_{\rm one}\|_1=U\triangleq(Q^d-1)/(Q-1)$.
As shown in Subsection~\ref{s4_1}, the integer remainder $t_1(\boldsymbol n)=\left\langle\boldsymbol a_{\rm one}^\top\boldsymbol n\right\rangle_{Q^d}$ uniquely determines the folding integer vector $\boldsymbol n$ in $\mathcal F(\mathcal X_Q)$.
Since $t_1(\boldsymbol n)$ is an integer, it can be correctly recovered by rounding the noisy observation $\widetilde t_1$ modulo $Q^d$ when $\tau_1<1/2$, where $\tau_1$ is given by \eqref{eq:s5_error_bound}.
The same sufficient condition $\tau_1<1/2$ also follows from Theorem~\ref{thm:s5_robust_condition}, since the minimum Lee distance between distinct integer remainders is one.
Using \eqref{eq:s5_error_bound}, we obtain
\begin{equation}\label{eq:s5_single_robustness}
\epsilon_w<\bar\epsilon_w^{(1)} \triangleq\frac{\Delta/2-U\epsilon_r}{Q^d}.
\end{equation}

Next, consider the systematic precoder $\mathbf H_{\rm fam}$ in \eqref{eq:s4_full_family_precoder}, which uses $d$ mixing channels.
As shown in Subsection~\ref{s4_2}, the $d$ integer remainders $t_1(\boldsymbol n),\ldots,t_d(\boldsymbol n)$ jointly determine the folding integer vector $\boldsymbol n$ in $\mathcal F(\mathcal X_Q)$.
For $j=1,\ldots,d$, the $(d+j)$-th row vector of $\mathbf H_{\rm fam}$ is $\boldsymbol a_j^\top/Q$, where $\|\boldsymbol a_j\|_1=S\triangleq(Q-1)/(q-1)$.
By \eqref{eq:s5_error_bound}, all mixing channels have the same error bound $\tau_j=\tau\triangleq(Q\epsilon_w+S\epsilon_r)/\Delta$.
When $\tau<1/2$, rounding each noisy observation $\widetilde t_j$ modulo $Q$ recovers the correct integer remainder $t_j(\boldsymbol n)$, and hence the folding integer vector $\boldsymbol n$, with the same argument as above.
Thus, we obtain
\begin{equation}\label{eq:s5_original_robustness}
\epsilon_w<\bar\epsilon_w^{(d)} \triangleq\frac{\Delta/2-S\epsilon_r}{Q}.
\end{equation}

Comparing \eqref{eq:s5_single_robustness} and \eqref{eq:s5_original_robustness}, and noting that $U\ge S$, we have
\[
\bar\epsilon_w^{(d)} = Q^{d-1}\bar\epsilon_w^{(1)} +\frac{U-S}{Q}\epsilon_r \ge Q^{d-1}\bar\epsilon_w^{(1)}.
\]
Thus, when $\bar\epsilon_w^{(1)}>0$, the precoder with $d$ mixing channels tolerates an output error bound $\epsilon_w$ of the mixing channels at least $Q^{d-1}$ times as large as that of the precoder with a single mixing channel, while maintaining the same recoverable region and reconstruction accuracy.
This improvement comes from using $d$ integer remainders modulo $Q$, rather than a single integer remainder modulo $Q^d$, to jointly determine the folding integer vector $\boldsymbol n$.

Finally, consider adding one more mixing channel to the systematic precoder $\mathbf H_{\rm fam}$.
Choose integers $g\ge2$ and $L\ge1$ satisfying
\begin{equation}\label{eq:s5_g_condition}
\gcd(L,Q)=1, \qquad Q\ge Lg^d,
\end{equation}
and let $\boldsymbol\theta=L(g^{d-1},g^{d-2},\ldots,g,1)^\top$.
We choose an integer vector $\boldsymbol b\in\mathbb Z^d$ satisfying
\begin{equation}\label{eq:s5_extra_row}
\boldsymbol b\equiv\mathbf A^\top\boldsymbol\theta \pmod{Q\mathbf I_d}.
\end{equation}
The additional mixing channel corresponds to the $(2d+1)$-th row vector $\boldsymbol b^\top/Q$ of the extended precoding matrix
\begin{equation}\label{eq:s5_extended_precoder}
\mathbf H_{\rm ext} =
\begin{pmatrix}
\mathbf I_d\\[1mm]
\mathbf A/Q\\[1mm]
\boldsymbol b^\top/Q
\end{pmatrix}.
\end{equation}

By \eqref{eq:s5_ideal_digital_values} with $\boldsymbol s_j=\boldsymbol a_j$ from $\mathbf A$ and \eqref{eq:s5_extra_row}, the integer remainder provided by the additional mixing channel satisfies
\begin{equation}\label{eq:s5_redundant_relation}
t_{d+1}(\boldsymbol n)
=\left\langle\boldsymbol b^\top\boldsymbol n\right\rangle_Q
=\left\langle L\sum_{j=1}^d g^{d-j}t_j(\boldsymbol n)\right\rangle_Q.
\end{equation}
Thus, this additional integer remainder is determined by those of the first $d$ mixing channels and does not enlarge the recoverable region.

We next analyze the robustness of the extended precoder $\mathbf H_{\rm ext}$.
We first allow different output error bounds $\epsilon_{w,j}$ for the $d+1$ mixing channels.
Since $\|\boldsymbol a_j\|_1=S$ for $j=1,\ldots,d$, \eqref{eq:s5_error_bound} gives, for $j=1,\ldots,d$,
\begin{equation}\label{eq:s5_extended_error_bounds}
\tau_j=\frac{Q\epsilon_{w,j}+S\epsilon_r}{\Delta},
\quad
\tau_{d+1}=\frac{Q\epsilon_{w,d+1}+\|\boldsymbol b\|_1\epsilon_r}{\Delta}.
\end{equation}
We first establish a robust recovery condition for these individual error bounds and then consider a common output error bound $\epsilon_w$ to compare with the preceding results.

\begin{theorem}\label{thm:s5_improved_robustness}
Consider the extended precoder $\mathbf H_{\rm ext}$ in \eqref{eq:s5_extended_precoder}, with integers $g$ and $L$ satisfying \eqref{eq:s5_g_condition}.
For every input vector $\boldsymbol x\in\mathcal X_Q$, the correct folding integer vector $\boldsymbol n$ can be uniquely recovered from $\widetilde t_1,\ldots,\widetilde t_{d+1}$ if
\begin{equation}\label{eq:s5_extended_tau_condition}
\tau_j<\frac{g}{2},\quad \text{for all }j=1,\ldots,d,
\quad \text{and}\quad
\tau_{d+1}<\frac{L}{2}.
\end{equation}
By \eqref{eq:s5_extended_error_bounds}, these conditions are equivalent to
\begin{equation}\label{eq:s5_channelwise_robustness}
\begin{aligned}
\epsilon_{w,j} &< \frac{g\Delta/2-S\epsilon_r}{Q}, &&j=1,\ldots,d,\\
\epsilon_{w,d+1} &< \frac{L\Delta/2-\|\boldsymbol b\|_1\epsilon_r}{Q}.
\end{aligned}
\end{equation}
\end{theorem}

\begin{proof}
Consider any two distinct folding integer vectors $\boldsymbol v,\boldsymbol v'\in\mathcal F(\mathcal X_Q)$.
If $d_{L,Q}(t_j(\boldsymbol v),t_j(\boldsymbol v'))\ge g$ for some $j=1,\ldots,d$, then \eqref{eq:s5_robust_condition} is satisfied by $\tau_j<g/2$.

Otherwise, for each $j=1,\ldots,d$, there exists an integer $u_j$ such that $t_j(\boldsymbol v)-t_j(\boldsymbol v') \equiv u_j\pmod Q$ and $|u_j|\le g-1$.
Since the first $d$ integer remainders uniquely determine the folding integer vector over $\mathcal X_Q$, at least one $u_j$ must be nonzero.
Let $\ell$ be the smallest index with $u_\ell\ne0$.
By \eqref{eq:s5_redundant_relation}, we have
\[
t_{d+1}(\boldsymbol v)-t_{d+1}(\boldsymbol v') \equiv T\pmod Q,
\quad
T=L\sum_{j=\ell}^d g^{d-j}u_j.
\]
Since $|u_\ell|\ge1$ and $|u_j|\le g-1$, we obtain
\[
\begin{aligned}
|T| &\ge Lg^{d-\ell}-L(g-1)\sum_{j=\ell+1}^d g^{d-j}=L,\\
|T| &\le L(g-1)\sum_{j=1}^d g^{d-j} =L(g^d-1)\le Q-L,
\end{aligned}
\]
where the last inequality follows from \eqref{eq:s5_g_condition}.
Therefore,
\[
d_{L,Q}(t_{d+1}(\boldsymbol v),t_{d+1}(\boldsymbol v')) =\min\{|T|,Q-|T|\} \ge L>2\tau_{d+1}.
\]
Thus, \eqref{eq:s5_robust_condition} holds for every pair of distinct folding integer vectors, and
Theorem~\ref{thm:s5_robust_condition} guarantees correct recovery of $\boldsymbol n$.

Finally, \eqref{eq:s5_channelwise_robustness} follows by substituting \eqref{eq:s5_extended_error_bounds} into \eqref{eq:s5_extended_tau_condition}.
\end{proof}

To compare with the preceding results, we now use the common output error bound $\epsilon_w$.
By \eqref{eq:s5_channelwise_robustness}, robust recovery is guaranteed if
\begin{equation}\label{eq:s5_improved_bound}
\epsilon_w<\bar\epsilon_w^{(d+1)}
\triangleq\min\left\{
\frac{g\Delta/2-S\epsilon_r}{Q},
\frac{L\Delta/2-\|\boldsymbol b\|_1\epsilon_r}{Q}
\right\}.
\end{equation}
If $\|\boldsymbol b\|_1\le LS$ and $\bar\epsilon_w^{(d)}>0$, comparison with \eqref{eq:s5_original_robustness} gives
\[
\bar\epsilon_w^{(d+1)} \ge\min\{g,L\}\bar\epsilon_w^{(d)}.
\]
Thus, when $L\ge2$, the additional mixing channel increases the guaranteed error tolerance by at least a factor of $\min\{g,L\}$, while maintaining the same recoverable region and reconstruction accuracy.
This improvement comes from the additional integer remainder $t_{d+1}(\boldsymbol n)$ of the folding integer vector $\boldsymbol n$, which helps distinguish different possible folding integer vectors $\boldsymbol v \in \mathcal{F}(\mathcal X_Q)$ even when the $d$ integer remainders from the first $d$ mixing channels of the folding integer vector cannot be recovered by individual roundings as the errors may exceed $1/2$ as shown in \eqref{eq:s5_extended_tau_condition}.

The robustness conditions in this Subsection admit $O(d)$ robust reconstruction algorithms for all three proposed systematic precoders.
The detailed algorithms and complexity analyses are provided in the Appendix.

\subsection{A Three-Dimensional Example}\label{s5_4}

We now consider a three-dimensional example to compare the number of scalar modulo ADCs and total output bits required by the proposed precoding approach and conventional multi-channel modulo sampling applied separately to each input component.
Quantization is the only source of error, and each scalar modulo output is quantized independently, with at most eight output bits per scalar modulo ADC.
We consider the recoverable region $\mathcal X_{343}^{(3)}=[-343\Delta/2,343\Delta/2)^3$.
Let $\widehat{\boldsymbol x}$ denote the reconstructed input vector.
We require $\|\widehat{\boldsymbol x}-\boldsymbol x\|_\infty\le E$ for every input vector $\boldsymbol x\in\mathcal X_{343}^{(3)}$, where $E=\Delta/512$.

We first establish lower bounds on the required numbers of scalar modulo ADCs and total output bits.
Suppose a modulo sampling method produces a fixed-length output of $B$ bits.
Since there are at most $2^B$ distinct outputs, the decoder can produce at most $2^B$ different reconstructed vectors.
For any input vector $\boldsymbol x$ with its reconstruction $\widehat{\boldsymbol x}$, the required accuracy $\|\widehat{\boldsymbol x}-\boldsymbol x\|_\infty\le E$ implies that $\boldsymbol{x}$ must lie in the cube $\prod_{i=1}^3[\widehat x_i-E,\widehat x_i+E]$.
This cube has side length $2E$ in each dimension and hence volume $(2E)^3$.
Since the method must reconstruct every input vector in $\mathcal X_{343}^{(3)}$, the cubes corresponding to all possible reconstructed vectors must together cover the entire recoverable region.
There are at most $2^B$ such cubes, while the volume of $\mathcal X_{343}^{(3)}$ is $(343\Delta)^3$.
Therefore, we must have $2^B(2E)^3\ge(343\Delta)^3$, and then
\[
B\ge \left\lceil 3\log_2\frac{343\Delta}{2E} \right\rceil=50.
\]
This lower bound holds for any modulo sampling method with a fixed-length output of $B$ bits.
Since each scalar modulo ADC provides at most eight output bits, at least $\lceil50/8\rceil=7$ scalar modulo ADCs are required.
We next show that the proposed extended systematic precoder achieves both lower bounds.

Choose $d=3$, $q=7$, $Q=343$, $g=3$, and $L=12$, which satisfy \eqref{eq:s5_g_condition} since $\gcd(12,343)=1$ and $343\ge12\cdot3^3$.
From \eqref{eq:s4_family_A} and \eqref{eq:s5_extra_row}, the precoding matrix in \eqref{eq:s5_extended_precoder} becomes
\begin{equation}\label{eq:s5_example_matrix}
\mathbf H_{\rm ext} =
\begin{pmatrix}
\mathbf I_3\\[1mm]
\displaystyle\frac{1}{343}
\begin{pmatrix}
49 & 7 & 1\\
-1 & 49 & 7\\
-7 & -1 & 49\\
27 & 107 & -81
\end{pmatrix}
\end{pmatrix}.
\end{equation}
All seven scalar modulo ADCs use dynamic range $\Delta$.
We use uniform scalar quantization with eight bits for each systematic channel, seven bits for each of the first three mixing channels, and five bits for the additional mixing channel, achieving a total of $3\times8+3\times7+5=50$ output bits.

For a $b$-bit uniform scalar quantizer with midpoint reconstruction levels over an interval of width $\Delta$, the quantization error is bounded by $\Delta/2^{b+1}$.
Thus, $\epsilon_r=\Delta/512$, $\epsilon_{w,1}=\epsilon_{w,2}=\epsilon_{w,3}=\Delta/256$, and $\epsilon_{w,4}=\Delta/64$.
Since $S=57$ and $\|\boldsymbol b\|_1=215$, \eqref{eq:s5_extended_error_bounds} gives
\[
\tau_1=\tau_2=\tau_3=\frac{743}{512}<\frac32,
\qquad
\tau_4=\frac{2959}{512}<6.
\]
These bounds satisfy \eqref{eq:s5_extended_tau_condition}.
Therefore, Theorem~\ref{thm:s5_improved_robustness} and the reconstruction algorithm in the Appendix guarantee $\|\widehat{\boldsymbol x}-\boldsymbol x\|_\infty\le\epsilon_r=E$ for every $\boldsymbol x\in\mathcal X_{343}^{(3)}$.

For comparison, we consider conventional multi-channel modulo sampling for scalar signals applied separately to each input component.
We allow arbitrary dynamic ranges for scalar modulo samplers and joint digital reconstruction, while using independent scalar quantization.
For each input component $x_i$, let $m_i$ and $B_i$ denote the numbers of scalar modulo ADCs and their total output bits, respectively.
The same argument used above gives $2^{B_i}(2E)\ge343\Delta$, so $B_i\ge17$.
With at most eight output bits per scalar modulo ADC, we also have $m_i\ge\lceil17/8\rceil=3$.
Consequently, any such design requires at least $51$ output bits and $9$ scalar modulo ADCs.

Thus, the proposed extended systematic precoder achieves both lower bounds of 50 total output bits and $7$ scalar modulo ADCs, whereas the conventional multi-channel modulo sampling applied separately to each input component requires at least 51 bits and $9$ ADCs under independent scalar quantization.

\section{Numerical Simulations}\label{s6}

In this section, we use numerical simulations to illustrate the robustness improvements achieved by increasing the number of mixing channels, as established in Subsection~\ref{s5_2}, and compare with the conventional scalar multi-channel modulo sampling.

For the simulations, we set $d=3$, $q=3$, $Q=27$, $g=L=2$, and $\Delta=1$.
Consider three systematic precoders with $k=1,3$ and $4$ mixing channels, given by \eqref{eq:s4_systematic_precoder}, \eqref{eq:s4_full_family_precoder}, and \eqref{eq:s5_extended_precoder}, respectively.
For the single mixing channel case, $q$ is replaced by $Q$ in \eqref{eq:s4_systematic_precoder}.
For the extended precoder, i.e., $k=4$, we choose $\boldsymbol b=(8,4,11)^\top$ according to \eqref{eq:s5_extra_row}.
For comparison, we also consider the conventional scalar 2-channel modulo sampling applied separately to each input component, using two scalar modulo samplers with dynamic ranges $\Delta$ and $Q\Delta/(Q+1)$ per component.
This conventional method uses six scalar modulo samplers, the same number as the precoder with three mixing channels.
The three systematic channels of each precoder and the first sampler for each input component of the conventional method use 10-bit uniform scalar quantization over $[-\Delta/2,\Delta/2)$, which gives $\epsilon_r=\Delta/2048$.

To evaluate robustness, we vary $\epsilon_w/\Delta$ over 51 logarithmically spaced values from $10^{-6}$ to $10^{-1}$.
Unlike the systematic channels with fixed 10-bit quantization, the mixing channels and the second channel of the 2-channel modulo sampling are not assigned a fixed quantization resolution, instead, independent errors with a variable bound $\epsilon_w$ are added to their modulo outputs.
For each value of $\epsilon_w$, we generate $N=100{,}000$ independent input vectors uniformly over $\mathcal X_{27}^{(3)}$.
The modulo output vector $\boldsymbol r=\mathcal M_\Delta(\boldsymbol x)$ is quantized using independent 10-bit uniform scalar quantization to obtain $\widetilde{\boldsymbol r}$, which is used by all four methods.
For each mixing channel of the proposed precoders, an independent error $e_{w,j}\sim\operatorname{Unif}[-\epsilon_w,\epsilon_w]$ is added to its modulo output.
For the conventional 2-channel modulo sampling, independent errors with the same distribution are added to the modulo outputs of the second sampler for each input component for a fair comparison.

We estimate the folding integer vector using the reconstruction algorithms in the Appendix for the three proposed systematic precoders and robust CRT for the conventional method.
For all four methods, we then reconstruct the input as $\widehat{\boldsymbol x}=\widetilde{\boldsymbol r}+\Delta\widehat{\boldsymbol n}$.
We evaluate the reconstruction mean squared error (MSE) as $\mathrm{MSE} =\frac{1}{Nd}\sum_{s=1}^N \left\| \widehat{\boldsymbol x}^{(s)}-\boldsymbol x^{(s)} \right\|_2^2$.

\begin{figure}[htbp]
\centering
\includegraphics[width=0.85\columnwidth]{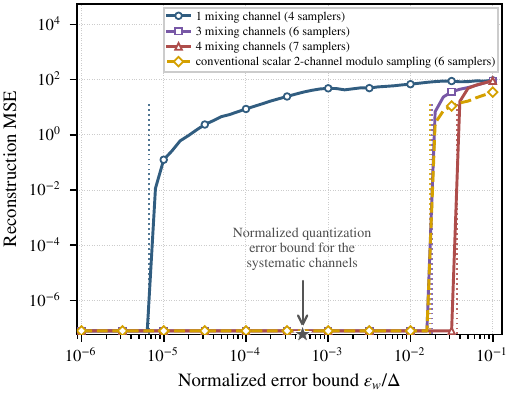}
\caption{Reconstruction MSE versus the normalized error bound $\epsilon_w/\Delta$ for systematic precoders with $1$, $3$, and $4$ mixing channels, and conventional scalar 2-channel modulo sampling applied separately to each input component.
The blue, purple, red, and yellow vertical dotted lines indicate the normalized sufficient error bound thresholds $\bar\epsilon_w^{(1)}/\Delta$, $\bar\epsilon_w^{(3)}/\Delta$, $\bar\epsilon_w^{(4)}/\Delta$, and $\bar\epsilon_w^{(\mathrm{conv})}/\Delta$, respectively.
The gray star on the horizontal axis indicates the normalized quantization error bound $\epsilon_r/\Delta=1/2048$ of the systematic channels.}
\label{fig:s6_robustness}
\end{figure}

Fig.~\ref{fig:s6_robustness} shows the reconstruction MSE of the four methods for different values of $\epsilon_w/\Delta$.
For the conventional method, let $\bar\epsilon_w^{(\mathrm{conv})}=\Delta/[2(Q+1)]-\epsilon_r$ denote its sufficient error bound threshold.
The blue, purple, red, and yellow vertical dotted lines indicate the normalized sufficient error bound thresholds $\bar\epsilon_w^{(1)}/\Delta$, $\bar\epsilon_w^{(3)}/\Delta$, $\bar\epsilon_w^{(4)}/\Delta$, and $\bar\epsilon_w^{(\mathrm{conv})}/\Delta$, which are approximately $6.62\times10^{-6}$, $0.01828$, $0.03662$, and $0.01737$, respectively.
For small $\epsilon_w$, all four methods have nearly the same MSE because the folding integer vector is correctly recovered, leaving only the quantization error of $\boldsymbol r$.
As $\epsilon_w$ increases, the MSE first rises for the precoder with one mixing channel.
The conventional method and the precoder with $3$ mixing channels begin to show reconstruction errors at similar error levels, while the precoder with $4$ mixing channels maintains a low MSE over a larger range of $\epsilon_w$.
These results agree with the theoretical robustness improvement in Subsection~\ref{s5_2}.

\section{Conclusion}\label{s7}

This paper proposed a memoryless precoded modulo sampling framework for vector-valued signals using scalar modulo samplers.
Under constraints on sampler dynamic ranges and error amplification, we established fundamental lower bounds of $d+1$ scalar modulo samplers and $2d$ weighted connections in the precoder for extending the recoverable region.
A systematic precoder was proposed, achieving both lower bounds with only one additional mixing channel, whereas the conventional multi-channel modulo sampling applied separately to each input component requires at least $2d$ scalar modulo samplers.
We also showed that the scalar integer remainder of a folding integer vector provided by the mixing channel determines a vector remainder of the folding integer vector modulo a non-diagonal integer matrix, establishing a connection to MD-CRT.
For bounded errors in the modulo outputs, additional mixing channels can improve guaranteed error tolerance without changing the recoverable region or reconstruction accuracy once the folding integer vector is correctly recovered.
It should be emphasized that in our proposed framework, no correlation or structure is assumed across the components of a vector in a vector-valued signal.
Finally, a three-dimensional example with quantization as the only source of error demonstrated that our proposed precoder achieves both the minimum total number of output bits and the minimum number of scalar modulo ADCs using independent uniform scalar quantization.
Under the same constraint, the conventional multi-channel modulo sampling applied separately to each input component requires more of both.

\appendix[Robust Reconstruction Algorithm]

We now consider efficient robust reconstruction for the three systematic precoders with one, $d$, and $d+1$ mixing channels studied in Subsection~\ref{s5_2}.
For each precoder, the digital processor first computes the noisy observations $\widetilde t_1,\ldots,\widetilde t_k$ using \eqref{eq:s5_noisy_remainder}.
When $k=1$ or $k=d$, the sufficient robustness conditions in Subsection~\ref{s5_2} ensure $\tau_j<1/2$ for every mixing channel.
Thus, rounding $\widetilde t_j$ to the nearest integer modulo $Q_j$ recovers the correct integer remainder $t_j(\boldsymbol n)$.
For $k=d+1$, however, the condition in \eqref{eq:s5_extended_tau_condition} allows $\tau_i$ to exceed $1/2$ for $i=1,\ldots,d$, so individual rounding may not recover the correct $t_i(\boldsymbol n)$.
We instead use the additional noisy observation $\widetilde t_{d+1}$ to recover $t_1(\boldsymbol n),\ldots,t_d(\boldsymbol n)$ jointly.

Under \eqref{eq:s5_extended_tau_condition}, we have $d_{L,Q}(\widetilde t_i,t_i(\boldsymbol n)) \le\tau_i<g/2$ for $i=1,\ldots,d$.
Thus, $t_i(\boldsymbol n)$ must be congruent modulo $Q$ to an integer in the interval $(\widetilde t_i-g/2,\widetilde t_i+g/2)$, which contains at most $g$ integers.
Let $p_i=\lfloor\widetilde t_i-g/2\rfloor+1$.
Then the correct integer remainder satisfies
\begin{equation}\label{eq:supp_candidates}
t_i(\boldsymbol n)=\langle p_i+\gamma_i\rangle_Q,
\qquad i=1,\ldots,d,
\end{equation}
where $\gamma_i\in\{0,\ldots,g-1\}$ is unknown.

We next use the additional noisy observation $\widetilde t_{d+1}$ to determine $\gamma_1,\ldots,\gamma_d$ jointly without searching over their $g^d$ possible combinations.
For the additional mixing channel, \eqref{eq:s5_noisy_remainder} and the error analysis in Subsection~\ref{s5_1} give
\[
\widetilde t_{d+1}
=\left\langle t_{d+1}(\boldsymbol n)
+\frac{Q\eta_{d+1}}{\Delta}\right\rangle_Q,
\]
where $\eta_{d+1}=e_{w,d+1}-\boldsymbol b^\top\boldsymbol e_r/Q$.
By substituting \eqref{eq:s5_redundant_relation} and \eqref{eq:supp_candidates} into this expression, we obtain
\[
\begin{aligned}
\widetilde t_{d+1}
&=\left\langle
L\sum_{i=1}^d g^{d-i}t_i(\boldsymbol n)
+\frac{Q\eta_{d+1}}{\Delta}
\right\rangle_Q\\
&=\left\langle
L\sum_{i=1}^d g^{d-i}(p_i+\gamma_i)
+\frac{Q\eta_{d+1}}{\Delta}
\right\rangle_Q.
\end{aligned}
\]
Since $p_1,\ldots,p_d$ are known, the digital processor removes their contribution by computing
\[
\zeta=\left\langle
\widetilde t_{d+1}
-L\sum_{i=1}^d g^{d-i}p_i
\right\rangle_Q.
\]
Let $J=\sum_{i=1}^d g^{d-i}\gamma_i$, where $0\le J<g^d$.
We then have
\begin{equation}\notag
\zeta=\left\langle
LJ+\frac{Q\eta_{d+1}}{\Delta}
\right\rangle_Q.
\end{equation}

Let $\xi=LJ+Q\eta_{d+1}/\Delta$.
Since $0\le J<g^d$, $|Q\eta_{d+1}/\Delta|\le\tau_{d+1}<L/2$ by \eqref{eq:s5_error_bound} and \eqref{eq:s5_extended_tau_condition}, and $Q\ge Lg^d$ by \eqref{eq:s5_g_condition}, we have
\[
-L/2<\xi<Q-L/2.
\]
If $\xi\ge0$, then $\zeta=\xi<Q-L/2$.
Since $|\zeta/L-J|<1/2$, rounding $\zeta/L$ recovers the correct $J$.
If $\xi<0$, then $J=0$, because $J\ge1$ would imply $\xi>L/2$.
In this case, the modulo operation gives $\zeta=Q+\xi>Q-L/2$.
Conversely, if $\zeta>Q-L/2$, then $\xi$ must be negative because a nonnegative $\xi$ is always smaller than $Q-L/2$.
Thus, $\zeta>Q-L/2$ guarantees $J=0$.
The digital processor therefore recovers $J$ as
\[
J=
\begin{cases}
0, & \zeta>Q-L/2,\\[1mm]
\left\lfloor\zeta/L+1/2\right\rfloor,
& \text{otherwise}.
\end{cases}
\]
The integers $\gamma_1,\ldots,\gamma_d$ are then obtained as the base-$g$ digits of $J$.
Using these integers in \eqref{eq:supp_candidates} recovers the correct integer remainders $t_1(\boldsymbol n),\ldots,t_d(\boldsymbol n)$.

We have now recovered the correct integer remainders of the folding integer vector $\boldsymbol n$ from the noisy observations for all three precoders: $t_1(\boldsymbol n)$ for the precoder with one mixing channel, and $t_1(\boldsymbol n),\ldots,t_d(\boldsymbol n)$ for the other two precoders.
We next use these integer remainders to recover $\boldsymbol n$.
For the precoder with one mixing channel, we use the algorithm in Subsection~\ref{s4_1} with $q$ replaced by $Q$.
For the precoders with $d$ or $d+1$ mixing channels, let $\boldsymbol t=(t_1(\boldsymbol n),\ldots,t_d(\boldsymbol n))^\top$ denote the vector of these correct integer remainders.
By \eqref{eq:s5_ideal_digital_values}, we have $\mathbf A\boldsymbol n\equiv\boldsymbol t\pmod{Q\mathbf I_d}$.
Using the identity $\mathbf D\mathbf A=(Q+1)\mathbf I_d$ established in Subsection~\ref{s4_2}, we obtain $\boldsymbol n\equiv\mathbf D\boldsymbol t\pmod{Q\mathbf I_d}$.
Since $Q$ is odd, the folding integer vector $\boldsymbol n$ belongs to $\mathcal F(\mathcal X_Q)=\{-(Q-1)/2,\ldots,(Q-1)/2\}^d\subseteq\mathcal P(Q\mathbf I_d)$, where $\mathcal P(Q\mathbf I_d)=[-Q/2,Q/2)^d$ is the centered FPD of $Q\mathbf I_d$.
Therefore, $\boldsymbol n$ is exactly the vector remainder of $\mathbf D\boldsymbol t$ modulo $Q\mathbf I_d$ in its centered FPD.
Specifically, the digital processor recovers each component of $\boldsymbol n$ by computing
\[
\widehat n_i=
\left\langle
(\mathbf D\boldsymbol t)_i+\frac{Q-1}{2}
\right\rangle_Q-\frac{Q-1}{2},
\qquad i=1,\ldots,d.
\]
In all three cases, we obtain $\widehat{\boldsymbol n}=\boldsymbol n$.
The input is then reconstructed as $\widehat{\boldsymbol x}=\widetilde{\boldsymbol r}+\Delta\widehat{\boldsymbol n}$, with the error bound in \eqref{eq:s5_final_accuracy}.

Finally, we analyze the computational complexity for the precoder with $d+1$ mixing channels, which has the most involved reconstruction procedure among the three precoders.
The other two precoders require fewer reconstruction steps, so the following analysis also provides an $O(d)$ complexity bound for them.
By \eqref{eq:s5_noisy_remainder}, computing the noisy observations $\widetilde t_1,\ldots,\widetilde t_{d+1}$ requires evaluating $\boldsymbol a_j^\top\widetilde{\boldsymbol r}$, $j=1,\ldots,d$, and $\boldsymbol b^\top\widetilde{\boldsymbol r}$.
From \eqref{eq:s4_family_A}, we have
\begin{equation}\label{eq:supp_inner_product}
\boldsymbol a_{j+1}^\top\widetilde{\boldsymbol r}
=q\boldsymbol a_j^\top\widetilde{\boldsymbol r}
-(Q+1)\widetilde r_j,
\qquad j=1,\ldots,d-1.
\end{equation}
Thus, after the first inner product $\boldsymbol a_{1}^\top\widetilde{\boldsymbol r}$ is computed, the next $d-1$ inner products can be computed recursively via \eqref{eq:supp_inner_product}, using $O(d)$ operations in total.
The additional inner product $\boldsymbol b^\top\widetilde{\boldsymbol r}$ and all subsequent reconstruction steps also require $O(d)$ operations.
Since the structure of $\mathbf A$ does not require storing the full matrix and $\mathbf D$ is sparse, the overall digital reconstruction requires $O(d)$ arithmetic operations and $O(d)$ storage.

\end{document}